%% file: main.tex
\documentclass{article}
\usepackage{kr}

\usepackage{times}
\usepackage{url}
\usepackage[hidelinks]{hyperref}
\usepackage[utf8]{inputenc}
\usepackage[small]{caption}
\usepackage{amsmath}
\usepackage{amssymb}
\usepackage{amsthm}
\usepackage{thm-restate}
\usepackage{booktabs}
\usepackage{enumitem}
\setlist{leftmargin=*,labelsep=4pt}
\usepackage{xspace}
\usepackage{tikz}
\usetikzlibrary{arrows.meta,positioning}
\newtheorem{proposition}{Proposition}

\theoremstyle{definition}
\newtheorem{definition}{Definition}
\newtheorem{example}{Example}

\input{macros}

\title{Entity Resolution in Ontology-Based Data Access}

\author{%
Federico Scafoglieri
\affiliations
University of Applied Sciences and Arts of Southern Switzerland (SUPSI)\\
\emails
federico.scafoglieri@supsi.ch
}

\begin{document}

\maketitle

\begin{abstract}
In Ontology-Based Data Access (OBDA), queries over an ontology are rewritten, through mappings, into queries over the sources.
The mappings also build the entities of the ontology from source values, and distinct values yield distinct entities.
Hence, entity resolution (ER), the task of recognizing records that describe the same real-world individual, is limited to exact matching.
In this paper, we go beyond exact matching by introducing \emph{matching mappings}, which state that two entities built from the sources denote the same real-world individual, possibly based on similarity.
Matched entities, however, often have conflicting values, violating functionality assertions under the classical semantics.
We therefore adopt the semantics of Fagin et al.\ for ontologies of tgds and egds, where merged entities form equivalence classes and conflicting values are collected into sets, so that inconsistency never arises.
We first show that conjunctive query answering is no longer first-order rewritable as soon as matching mappings are present, even with an empty ontology.
Our main result asserts that, for linear tgds that do not interact with merges, if merges propagate acyclically, then query answering is rewritable in first-order logic with symmetric transitive closure.
Thus, it is in \Lclass in data complexity, and entities can be resolved at query time in recursive SQL, without materializing the merged data.
In contrast, cyclic propagation of merges can make query answering \PTIME-complete, even with two role functionalities.
Finally, we compare matching mappings with matching rules in the ontology.
In the acyclic case, pairwise rules, which depend only on the sources, can be compiled into matching mappings, whereas collective rules, which depend on other merges, in general cannot.
Conversely, matching mappings can express policies that no ontology can, such as matching only records of different sources.
\end{abstract}

\input{sections/introduction}
\input{sections/preliminaries}
\input{sections/framework}
\input{sections/answering}
\input{sections/compilation}
\input{sections/related}
\input{sections/conclusions}

\bibliographystyle{kr}
\bibliography{references}

\onecolumn
\appendix
\input{appendix}

\end{document}

%% file: macros.tex
\newcommand{\wrt}{w.r.t.\ }
\newcommand{\ra}{\rightarrow}
\newcommand{\tup}[1]{\langle #1 \rangle}
\renewcommand{\vec}[1]{\mathbf{#1}}

\newcommand{\K}{\mathcal{K}}
\newcommand{\T}{\mathcal{T}}
\newcommand{\DB}{\mathcal{A}}
\newcommand{\I}{\mathcal{I}}
\newcommand{\U}{\mathcal{U}}
\newcommand{\ST}{\Sigma_{\mathrm{T}}}
\newcommand{\SE}{\Sigma_{\mathrm{E}}}
\newcommand{\Sol}{\mathit{Sol}}
\newcommand{\cert}{\mathit{cert}}
\newcommand{\AD}{\mathit{adom}}
\newcommand{\ent}{\mathsf{e}}
\newcommand{\val}{\mathsf{v}}
\newcommand{\GB}{\mathit{GB}}

\newcommand{\SigE}{\mathbf{E}}
\newcommand{\SigV}{\mathbf{V}}

\newcommand{\Sch}{\mathcal{S}}
\newcommand{\SD}{D}
\newcommand{\Map}{\mathcal{M}}
\newcommand{\MA}{\mathcal{M}_{\mathsf{A}}}
\newcommand{\MM}{\mathcal{M}_{\approx}}
\newcommand{\Spec}{\mathcal{J}}
\newcommand{\R}{\mathcal{R}}
\newcommand{\Mt}{\mathit{Mt}}
\newcommand{\rew}{\mathit{rew}}
\newcommand{\unf}{\mathit{unf}}
\newcommand{\canon}{\mathit{rep}}
\newcommand{\FOSTC}{\textup{\textsc{FO}$+$\textsc{STC}}\xspace}
\newcommand{\ACz}{\textup{\textsc{AC}$^0$}\xspace}
\newcommand{\Lclass}{\textup{\textsc{L}}\xspace}
\newcommand{\PTIME}{\textup{\textsc{PTime}}\xspace}

\newcommand{\CI}{\mathit{CI}}
\newcommand{\Emp}{\mathit{Emp}}
\newcommand{\Wk}{\mathit{Works}}
\newcommand{\Jacc}{\mathit{Jacc}}
\newcommand{\hr}{\mathsf{hr}}
\newcommand{\crm}{\mathsf{crm}}
\newcommand{\tE}{\mathtt{e}}
\newcommand{\tC}{\mathtt{c}}
\newcommand{\tCo}{\mathtt{co}}
\newcommand{\str}[1]{\texttt{#1}}

\newcommand{\Wsol}{\mathcal{W}}

%% file: sections/introduction.tex
\section{Introduction}
\label{sec:introduction}

Ontology-Based Data Access (OBDA) provides a conceptual view over a set of data sources through an ontology, which is connected to the sources by declarative \emph{mappings}~\cite{PLCD08,XCKL18}.
The main appeal of OBDA is that queries are answered without materializing the data.
Indeed, \citeauthor{CDLLR07}~\shortcite{CDLLR07} showed that conjunctive queries are first-order (FO) rewritable for ontologies of the DL-Lite family, on which the OWL~2~QL profile is based~\cite{W3C12,MCHW12}.
The rewritings are unfolded through the mappings into queries over the sources, which the source DBMS evaluates.
The mappings also determine the entities of the ontology, typically IRIs, which they build at query time by applying \emph{templates} to source values.

Templates thereby perform a very specific form of \emph{entity resolution} (ER), the problem of recognizing records that describe the same real-world individual: two records are identified precisely when templates build the same entity from them.
This exact matching works when sources agree on the identifying values, but fails in the typical integration scenario, where different sources store the same individual under different keys and with similar but not identical values.
For instance, an HR database may store an employee \str{J.\ Doe} with key \str{1}, working for \str{Yahoo}, while a CRM database stores a customer \str{John Doe} with key \str{7} and phone \str{635}.
From the two keys, templates build two distinct entities, $\tE(\str{1})$ and $\tC(\str{7})$, so the query asking for the names of the \str{Yahoo} employees with phone \str{635} has no answer, although both records describe the same person.
More generally, queries that combine data from different sources miss answers, and aggregate queries count the same individual more than once, which is critical when aggregated data are defined over the ontology, as in multidimensional ontology-based data management (Multi-OBDM)~\cite{LLPS25}.
These failures have a common cause: the mappings fix the identity of entities once and for all, from exact values.

How can ER beyond exact matching be brought into OBDA?
One approach performs ER outside the system and provides its result as links between identifiers: \texttt{owl:sameAs} statements~\cite{CGHR15} or canonical IRIs~\cite{XHBR18}.
The links are then a fixed input, which must be consistent with the ontology: under the classical semantics, merging entities whose values conflict makes the specification inconsistent.
Another approach specifies ER by rules that merge entities.
This is the route of logic-based ER frameworks, where matching rules act on the data alone~\cite{ArRS09,BiCG22} or interact with an ontology that derives new facts.
In the framework of \citeauthor{FKLPS23}~\shortcite{FKLPS23}, rules group the entities that denote the same individual into equivalence classes and collect conflicting values into \emph{sets}, so that merging never makes the knowledge base inconsistent.
These frameworks, however, assume that the data are given explicitly, whereas in OBDA they are virtual, and materializing them would forgo the main appeal of OBDA.
Moreover, similarity tests depend on the format of the sources: which columns to compare, how names are encoded, which records are worth comparing at all (\emph{blocking}).
Such knowledge is precisely what mappings encode.

We therefore bring ER into the mappings themselves, by extending them with \emph{matching mappings} $\varphi(\vec{x})\leadsto f(\vec{x}_1)\approx g(\vec{x}_2)$, which state that, for every answer to the source query $\varphi$, the entities built by the templates $f$ and $g$ denote the same real-world individual. The source query can contain similarity tests and blocking conditions, which are thus evaluated at the sources.
In the example, a matching mapping can join the HR and CRM tables and compare names by Jaccard similarity, so that $\tE(\str{1})$ and $\tC(\str{7})$ are merged.
Since matching mappings depend only on the sources, the merges they induce can be computed first, and the ontology then reasons over the merged entities.
The ontology consists of tuple-generating dependencies (tgds), which derive new facts, and equality-generating dependencies (egds), which derive further merges.
Merged entities, however, may have conflicting values: if the ontology states that each person has one name, then merging $\tE(\str{1})$ and $\tC(\str{7})$ makes the specification inconsistent under the classical semantics.
To tolerate such conflicts, we adopt the semantics of \citeauthor{FKLPS23}~\shortcite{FKLPS23}, under which the query returns the set of names $\{\str{J.\ Doe},\str{John Doe}\}$ (Example~\ref{ex:running}).

Our main goal in this paper is to understand the consequences of this extension.
Two questions arise naturally.
First, can queries still be answered by rewriting them over the sources, as in classical OBDA?
Second, which part of ER should be specified in the mappings, and which in the ontology?

\smallskip
\noindent\textbf{Summary of results.} We first define ER-aware OBDA specifications and their semantics, for ontologies with arbitrary tgds and egds, and reduce every specification to a knowledge base of \citeauthor{FKLPS23}~\shortcite{FKLPS23}, whose reasoning algorithms can thus be reused (Section~\ref{sec:framework}).

We then turn to the first question (Section~\ref{sec:answering}).
Our first result establishes that query answering is not FO-rewritable as soon as matching mappings are present, even when the ontology is empty, since matches must be closed under transitivity.
This contrasts sharply with classical OBDA.
On the positive side, our main result identifies a class of specifications for which symmetric transitive closure is all that is needed beyond FO.
We consider ontologies with linear tgds, attribute functionalities, and \emph{two-atom entity-egds}, which merge two entities by comparing two atoms; the latter include role functionalities and some \emph{collective} matching rules, i.e., rules whose decisions depend on other merges.
We show that, under syntactic conditions ensuring that tgds do not interact with merges, if merges propagate acyclically, as from persons to their employers, then conjunctive queries are rewritable into FO with symmetric transitive closure, hence answerable in \Lclass in data complexity and expressible in recursive SQL.
The proof applies the tgds classically and the merges afterwards, and describes in closed form a most general solution, even when the tgds generate infinitely many facts and the procedure of \citeauthor{FKLPS23}~\shortcite{FKLPS23} does not terminate.
Our main result thus shows that queries can still be answered by rewriting them over the sources, provided that the rewritings may use recursion: entities are resolved at query time, within the rewritten query, without materializing the merged data.
In contrast, cyclic propagation of merges can make query answering \PTIME-complete, even with two role functionalities, as we show by a reduction from path systems; this is reminiscent of how functionality assertions raise data complexity in DL-Lite without the unique name assumption~\cite{ACKZ09}.

We also relate our semantics to the two kinds of links recalled above.
For ontologies of constant-free tgds, query answering reduces to classical query answering over mappings with canonical IRIs~\cite{XHBR18}, thus justifying them formally.
Moreover, for the acyclic specifications above, if tgds introduce no unknown values in merged attributes, then our semantics coincides with the classical reading of matches as \texttt{owl:sameAs} links whenever the latter is consistent.

Finally, we turn to the second question (Section~\ref{sec:compilation}), by comparing matching mappings with the matching rules of \citeauthor{FKLPS23}~\shortcite{FKLPS23}.
Similarity tests can always be moved from the ontology to the mappings, so that, as far as the semantics is concerned, the ontology can be assumed to be free of them.
As for the rules themselves, we show that pairwise rules, whose decisions depend only on the source data, such as a rule merging persons with similar names, can be compiled into matching mappings, in particular for the specifications of our main result.
In contrast, collective rules, such as a rule merging persons with similar names who work for the same company, in general cannot, since they require a fixpoint that no first-order source query with \ACz built-ins expresses.
Conversely, matching mappings can express source-aware policies that no ontology can, such as matching only records from different sources, as in the example.
The two formalisms are therefore incomparable.
Together, these results suggest a division of labor: the similarity-based and pairwise part of ER can go to the mappings, whereas the propagation of merges belongs to the ontology.
Related work is discussed in Section~\ref{sec:related}.
Full proofs are given in the appendix.

%% file: sections/preliminaries.tex
\section{Preliminaries}
\label{sec:preliminaries}

In this section, we recall the framework of \citeauthor{FKLPS23}~\shortcite{FKLPS23} for entity resolution in knowledge bases, to which we refer for details, and the basic notions of OBDA.

\smallskip
\noindent\textbf{Syntax.} We use pairwise disjoint countably infinite sets $\SigE$ of \emph{entities}, $\SigV$ of \emph{values}, and of variables.
Entities and values are \emph{constants}.
Predicates are partitioned into \emph{KB predicates} and \emph{built-in predicates}.
Each argument of a predicate has a \emph{type}, $\ent$ (entity) or $\val$ (value), and arguments of built-ins are of type $\val$; we write the types of a predicate as a tuple, e.g., $\tup{\ent,\val}$.
A \emph{position} $P[i]$ is a pair formed by a predicate $P$ and one of its arguments.
An \emph{atom} $P(t_1,\ldots,t_n)$ has, at each argument, a variable or a constant of the corresponding type; it is a KB atom or a built-in atom according to $P$, and it is \emph{ground} if it has no variables.
A variable is an \emph{entity-variable} or a \emph{value-variable} according to the type of the arguments where it occurs.

A \emph{tgd} is a formula $\forall\vec{x}(\phi(\vec{x})\ra\exists\vec{y}\,\psi(\vec{x},\vec{y}))$, where the \emph{body} $\phi$ and the \emph{head} $\psi$ are conjunctions of atoms, and $\psi$ has no built-in atoms and no constants.
The variables in $\vec{y}$ are \emph{existential}, and those of $\vec{x}$ that occur in $\psi$ are \emph{frontier} variables.
A tgd is \emph{linear} if its body is a single atom.
An \emph{egd} is a formula $\forall\vec{x}(\phi(\vec{x})\ra y=z)$, with body $\phi$, where $y,z$ are in $\vec{x}$ and are either both entity-variables (\emph{entity-egd}) or both value-variables (\emph{value-egd}).
Variables of built-in atoms also occur in KB atoms, and in value-egds $y,z$ do not occur in built-in atoms.
A \emph{knowledge base} (KB) is a pair $\K=(\T,\DB)$, where the TBox $\T$, which we also call the \emph{ontology}, is a finite set of tgds and egds, and the ABox $\DB$ is a finite set of ground KB atoms.
Predicates may have any arity, as in ontologies expressed by existential rules~\cite{CaGL12}, whereas OBDA usually adopts DL-Lite ontologies~\cite{CDLLR07}, which only use unary and binary predicates.
The entities and values of $\K$ are those occurring in $\T$ or $\DB$.
Built-ins are interpreted by a fixed set $\GB$ of ground built-in atoms, and $\DB$ implicitly contains the atoms of $\GB$ over the values of $\K$.

\smallskip
\noindent\textbf{Semantics.} We use infinite sets of \emph{entity-nulls} and \emph{value-nulls}.
An \emph{instance} $\I$ of $\K$ comes with an equivalence relation $\sim$ over the entities of $\K$ and entity-nulls, whose equivalence classes we simply call \emph{classes}; $[e]$ denotes the class of $e$, and we write $[e_1,\ldots,e_k]$ for the class $\{e_1,\ldots,e_k\}$.
Then $\I$ is a set of \emph{facts} $P(T_1,\ldots,T_n)$, where each $T_i$ at an entity argument is a class, and each $T_i$ at a value argument is a non-empty set of values of $\K$ and value-nulls.
We call the $T_i$'s \emph{cells}.
An \emph{assignment} $\mu$ from a conjunction of atoms $\phi$ to an instance $\I$ maps each atom of $\phi$ to a fact of $\I$ with the same predicate, each entity-variable to a class, which is the cell at each of its occurrences, each \emph{occurrence} of a value-variable $x$ to the cell at the corresponding position, so that all the cells assigned to the occurrences of $x$ have a non-empty intersection $\mu^\cap(x)$, and each constant to a cell containing it.
Thus, joins between values hold when the sets of values intersect.
An instance $\I$ satisfies an entity-egd if every assignment from its body maps $y$ and $z$ to the same class; a value-egd if every assignment maps all occurrences of $y$ and $z$ to the same set; a tgd if every assignment $\mu$ from its body can be extended to an assignment $\mu'$ from its head that maps each frontier entity-variable to the same class as $\mu$ and such that $\mu^\cap(x)\subseteq\mu'^\cap(x)$ for each frontier value-variable $x$.
$\I$ satisfies a ground atom $P(c_1,\ldots,c_n)$ if it has a fact $P(T_1,\ldots,T_n)$ with $c_i\in T_i$ for all $i$.
$\I$ is a \emph{solution} of $\K$ if it satisfies $\T$ and $\DB$; $\Sol(\K)$ is the set of solutions.

A tuple of sets $\vec{T}$ \emph{dominates} $\vec{T}'$, written $\vec{T}'\leq\vec{T}$, if $T'_i\subseteq T_i$ for all $i$.
A \emph{homomorphism} $h$ from $\I$ to $\I'$ maps each constant to itself and each null to a constant or a null of the same type, so that, for every fact $P(\vec{T})$ of $\I$, the tuple $h(\vec{T})$ of the images of its cells is dominated by $\vec{T}'$ for some fact $P(\vec{T}')$ of $\I'$.
A solution is \emph{universal} if it has a homomorphism into every solution.
For a conjunctive query (CQ) $q(\vec{x})=\exists\vec{y}\,\phi(\vec{x},\vec{y})$, where $\phi$ is a conjunction of KB atoms, the \emph{answers} $q^\I$ are the tuples formed by the classes $\mu(x)$ of the entity-variables and the sets $\mu^\cap(x)$ of the value-variables of $\vec{x}$, for the assignments $\mu$ from $\phi$ to $\I$.
A tuple is \emph{null-free} if its components contain no nulls.
A null-free tuple $\vec{T}$ is a \emph{certain answer}, written $\vec{T}\in\cert(q,\K)$, if every solution has an answer that dominates $\vec{T}$, and $\vec{T}$ is maximal with this property.

\smallskip
\noindent\textbf{Basic results.} We recap the results of \citeauthor{FKLPS23}~\shortcite{FKLPS23} on the chase and on query answering that we use in the paper, together with a simple extension.
Their \emph{chase} starts from the ABox and repeatedly applies the rules: entity-egds merge classes, value-egds merge cells, and tgds add facts possibly with fresh nulls.
A \emph{chase sequence} is a sequence of such steps; it \emph{terminates} if it is finite and no rule is applicable at its end.
When an egd equates two distinct constants, this chase merges them, whereas the classical chase, recalled below, fails.
The following proposition states its main properties.

\begin{proposition}[{\protect\citeauthor{FKLPS23}~\protect\citeyear{FKLPS23}, Thm.~2}]
\label{prop:chase}
Let $\K$ be a KB. Then the chase of $\K$ never fails, and, if it terminates, its result is a universal solution of $\K$.
\end{proposition}

The following proposition shows that certain answers can be obtained from any universal solution, finite or infinite.

\begin{proposition}[{\protect\citeauthor{FKLPS23}~\protect\citeyear{FKLPS23}, Thm.~1}]
\label{prop:univ-answers}
Let $\K$ be a KB, let $\U$ be a universal solution of $\K$, let $q$ be a CQ, and let $A$ be the set of tuples obtained from the tuples of $q^\U$ by removing all nulls from each component, and discarding the tuples with an empty component.
Then $\cert(q,\K)$ is the set of maximal tuples of $A$ \wrt $\leq$.
\end{proposition}

When the TBox only contains egds, the chase always terminates~\cite{FKLPS23}. We also need a polynomial bound on the number of its steps.

\begin{restatable}{lemma}{rsLemEgdPtime}
\label{lem:egd-ptime}
Let $\K=(\T,\DB)$ be a KB such that $\T$ only contains egds.
Then every chase sequence of $\K$ has length polynomial in the size of $\DB$.
Hence, for a fixed $\T$, a universal solution of $\K$ can be computed in polynomial time in the size of $\DB$.
\end{restatable}

\smallskip
\noindent\textbf{Classical chase.} The \emph{classical chase}~\cite{CaGK13} works under the classical semantics, where egds equate terms, and it \emph{fails} when an egd equates two distinct constants.
For a set $\Sigma$ of tgds and a set $\DB$ of ground atoms, the classical chase of $\DB$ \wrt $\Sigma$ applies each tgd once for each homomorphism from its body, in a fair order, adding its head with fresh nulls.
Its result may be infinite, and it is a universal model of $\DB$ and $\Sigma$, i.e., it maps homomorphically into each of their models.

\smallskip
\noindent\textbf{Positions.} Let $\T=\ST\cup\SE$, with $\ST$ the tgds and $\SE$ the egds.
A position is \emph{active} if some value-egd of $\SE$ has $y$ or $z$ at it, and \emph{passive} otherwise.
A position is \emph{affected}~\cite{CaGK13} if it hosts an existential variable in a tgd head or, inductively, it hosts a frontier variable that occurs in the body only at affected positions.
In the classical chase with tgds, nulls only occur at affected positions.

\smallskip
\noindent\textbf{OBDA.} A \emph{source schema} $\Sch$ is a relational schema, and a \emph{source database} $\SD$ is a finite instance of $\Sch$.
Source queries are FO queries over $\Sch$, the core of SQL, which may use built-in predicates, interpreted as $\GB$ (in practice, user-defined functions).
We fix a set of \emph{templates}, i.e., function symbols $f$ that build an entity $f(\vec{c})\in\SigE$ from a tuple $\vec{c}$ of values occurring in the sources.
Distinct templates or distinct arguments yield distinct entities, as usual for IRI templates.
A (GAV) \emph{mapping assertion} has the form $\varphi(\vec{x})\leadsto\psi(\vec{x})$, where $\varphi$ is a source query and $\psi$ is a conjunction of KB atoms whose terms, at entity arguments, are templates applied to variables in $\vec{x}$ and, at value arguments, variables in $\vec{x}$.
Given a set $\MA$ of assertions, $\MA(\SD)$ is the set of ground atoms obtained by evaluating each $\varphi$ over $\SD$ and instantiating $\psi$, called the \emph{retrieved database}.
A classical OBDA specification $\tup{\T,\MA,\Sch}$ and a source database $\SD$ are thus interpreted as the KB $(\T,\MA(\SD))$.
Under the classical semantics, the \emph{classical certain answers} to a CQ are the tuples of constants that are answers in every first-order model of this KB, with built-ins interpreted by $\GB$.

%% file: sections/framework.tex
\section{ER-Aware OBDA}
\label{sec:framework}

In this section, we introduce our framework.
Its key ingredients are \emph{matching mappings}, which extend OBDA mappings with assertions stating that two entities built from the sources denote the same real-world individual. We define their syntax and semantics, illustrate them on a running example, and reduce specifications to knowledge bases of \citeauthor{FKLPS23}~\shortcite{FKLPS23}.

\begin{definition}
\label{def:matching}
Let $\varphi(\vec{x})$ be a source query, possibly with built-ins, let $f$ and $g$ be templates, and let $\vec{x}_1$ and $\vec{x}_2$ be tuples of variables of $\vec{x}$.
A \emph{matching mapping} is an expression of the form
\[
\varphi(\vec{x})\leadsto f(\vec{x}_1)\approx g(\vec{x}_2).
\]
\end{definition}

Intuitively, a matching mapping states that, for every answer to $\varphi$, the entities built by $f$ and $g$ denote the same real-world individual. Matching mappings are added to the usual mapping assertions:

\begin{definition}
\label{def:spec}
Let $\T$ be a TBox, let $\Sch$ be a source schema, and let $\MA$ be a finite set of mapping assertions and $\MM$ a finite set of matching mappings over $\Sch$.
An \emph{ER-aware OBDA specification} is a triple of the form $\Spec=\tup{\T,\Map,\Sch}$, where $\Map=\MA\cup\MM$.
\end{definition}

Given a source database $\SD$, the set $\MM(\SD)$ of \emph{matches} contains the pair $(f(\vec{c}_1),g(\vec{c}_2))$ for each matching mapping $\varphi(\vec{x})\leadsto f(\vec{x}_1)\approx g(\vec{x}_2)$ in $\MM$ and each answer $\vec{c}$ to $\varphi$ over $\SD$, where $\vec{c}_1$ and $\vec{c}_2$ are the projections of $\vec{c}$ on $\vec{x}_1$ and $\vec{x}_2$.
Instances of $\Spec$ and $\SD$ are defined as for KBs, where the entities and values are those occurring in $\T$ or in $\MA(\SD)$, together with the entities of the matches.
As for KBs, $\MA(\SD)$ implicitly contains the atoms of $\GB$ over these values.
The \emph{signature} of $\Spec$ is the set of KB predicates in $\T$ or in the heads of $\MA$.

\begin{definition}
\label{def:semantics}
Let $\Spec=\tup{\T,\Map,\Sch}$ be an ER-aware OBDA specification, let $\SD$ be a source database, and let $\I$ be an instance of $\Spec$ and $\SD$.
Then $\I$ is a \emph{solution} of $\Spec$ for $\SD$, written $\I\in\Sol(\Spec,\SD)$, if $\I$ satisfies $\T$ and $\MA(\SD)$ and, for every match $(a,b)\in\MM(\SD)$, $a$ and $b$ belong to the same class of $\I$, i.e., $a\sim b$.
\end{definition}

In words, matching mappings play the role of entity-egds whose bodies are evaluated on the sources.
Note that matches are not required to be symmetric or transitive: the semantics closes them, since classes form a partition.
A solution in $\Sol(\Spec,\SD)$ is \emph{universal} if it has a homomorphism into every solution in $\Sol(\Spec,\SD)$.
Certain answers are then defined as for KBs:

\begin{definition}
\label{def:cert}
Let $\Spec$ be an ER-aware OBDA specification, let $\SD$ be a source database, and let $q$ be a CQ over the signature of $\Spec$.
A null-free tuple of sets $\vec{T}$ is a \emph{certain answer} to $q$ over $\Spec$ and $\SD$, written $\vec{T}\in\cert(q,\Spec,\SD)$, if every $\I\in\Sol(\Spec,\SD)$ has an answer in $q^\I$ that dominates $\vec{T}$, and $\vec{T}$ is maximal with this property.
\end{definition}

Templates and matching mappings provide two levels of ER: templates build the same entity from records with equal identifying values, be they keys or combinations of attributes, while matching mappings merge entities whose values differ but are similar.

\begin{example}
\label{ex:running}
Consider two data sources: a human resources (HR) database, which stores employees and their employers, and a customer relationship management (CRM) database, which stores customers.
Let $\Sch$ have the table $\hr(\mathit{eid},\mathit{name},\mathit{phone},\mathit{comp})$, whose records give the identifier, name, phone, and employer of an employee, and the table $\crm(\mathit{cid},\mathit{fname},\mathit{tel})$, whose records give the identifier, full name, and phone of a customer.
Let $\SD$ contain
\[
\begin{array}{l}
\hr(\str{1},\str{J.\ Doe},\str{358},\str{Yahoo}),\\
\hr(\str{3},\str{Mary Doe},\str{358},\str{IBM}),\\
\crm(\str{7},\str{John Doe},\str{635}).
\end{array}
\]
The HR records describe \str{J.\ Doe}, who works for \str{Yahoo}, and \str{Mary Doe}, who works for \str{IBM}, and the CRM record describes the customer \str{John Doe}.
Intuitively, \str{J.\ Doe} and \str{John Doe} are the same person, recorded with different phones.
The ontology describes persons, their contact information, and their employers.
It has the predicates $\CI$ (contact information), with type $\tup{\ent,\val,\val}$, which relates a person to a name and a phone, $\Emp$, with type $\tup{\ent,\ent}$, which relates a person to an employer, and $\mathit{Pers}$, with type $\tup{\ent}$, for persons, and consists of
\[
\begin{array}{ll}
(t_1) & \CI(x,n,p)\ra\mathit{Pers}(x)\\
(e_1) & \CI(x,n,p)\wedge\CI(x,n',p')\ra n=n'\\
(e_2) & \CI(x,n,p)\wedge\CI(x,n',p')\ra p=p'\\
(e_3) & \Emp(x,z)\wedge\Emp(x,z')\ra z=z'.
\end{array}
\]
Here, $t_1$ states that every entity with contact information is a person, $e_1$ and $e_2$ state that each entity has at most one name and one phone, i.e., they are functionality assertions on the value arguments of $\CI$, called \emph{attributes}, and $e_3$ states that each person has at most one employer, i.e., it is a functionality assertion on $\Emp$, a \emph{role} between entities.
The templates $\tE$ and $\tC$ build employees and customers from their identifiers, and $\tCo$ builds companies from their names.
The mappings are
\[
\begin{array}{ll}
(m_1) & \hr(i,n,p,k)\leadsto\CI(\tE(i),n,p)\\
      & \qquad{}\wedge\Emp(\tE(i),\tCo(k))\\
(m_2) & \crm(i,n,p)\leadsto\CI(\tC(i),n,p)\\
(m_3) & \hr(i,n,p,k)\wedge\crm(j,n',p')\wedge\Jacc(n,n',0.6)\\
      & \qquad\leadsto\tE(i)\approx\tC(j),
\end{array}
\]
where $\Jacc$ holds if the Jaccard similarity of the character sets of two strings is at least the given threshold.
Thus, $m_1$ retrieves the contact information and the employer of each employee, $m_2$ the contact information of each customer, and $m_3$ states that an employee and a customer with similar names denote the same real-world individual. Matching mapping $m_3$ only compares records of different sources, and yields the match $(\tE(\str{1}),\tC(\str{7}))$: the similarity of \str{J.\ Doe} and \str{John Doe} is $5/8$, while that of \str{Mary Doe} and \str{John Doe} is $4/11$.
A universal solution is
\[
\begin{array}{l}
\CI([\tE(\str{1}),\tC(\str{7})],\{\str{J.\ Doe},\str{John Doe}\},\\
\qquad\{\str{358},\str{635}\}),\\
\CI([\tE(\str{3})],\{\str{Mary Doe}\},\{\str{358}\}),\\
\Emp([\tE(\str{1}),\tC(\str{7})],[\tCo(\str{Yahoo})]),\\
\Emp([\tE(\str{3})],[\tCo(\str{IBM})]),\\
\mathit{Pers}([\tE(\str{1}),\tC(\str{7})]),\ \mathit{Pers}([\tE(\str{3})]).
\end{array}
\]
Instead of making the specification inconsistent, the conflicting names and phones are collected into sets, and $\tC(\str{7})$ inherits the employer of $\tE(\str{1})$.
The query $q(n)=\exists x\,\CI(x,n,\str{635})\wedge\Emp(x,\tCo(\str{Yahoo}))$, asking for the names of Yahoo employees with phone \str{635}, has the certain answer $\tup{\{\str{J.\ Doe},\str{John Doe}\}}$.
Without $m_3$ it has no answer.
Under the classical semantics with $m_3$ read as \texttt{owl:sameAs}, the specification is inconsistent.
\end{example}

\noindent\textbf{Reduction to knowledge bases.} To reuse the chase and the universal solutions of \citeauthor{FKLPS23}~\shortcite{FKLPS23}, we reduce a specification and a source database to a KB.
The idea is to store the matches as facts and to merge them with an entity-egd.
Let $\Mt$ be a fresh predicate of type $\tup{\ent,\ent}$ and let $r_{\Mt}$ be the entity-egd $\Mt(x,y)\ra x=y$.
Given $\Spec=\tup{\T,\Map,\Sch}$ and a source database $\SD$, the KB of $\Spec$ and $\SD$ is $\K_{\Spec,\SD}=(\T\cup\{r_{\Mt}\},\DB_{\SD})$, whose ABox
\[
\DB_{\SD}=\MA(\SD)\cup\{\Mt(a,b)\mid(a,b)\in\MM(\SD)\}
\]
contains the retrieved database and one $\Mt$-fact for each match.
The following proposition shows that this reduction preserves solutions and certain answers.

\begin{restatable}{proposition}{rsPropReduction}
\label{prop:reduction}
Let $\Spec$ be an ER-aware OBDA specification and $\SD$ a source database.
Then an instance $\I$ of $\Spec$ and $\SD$ without $\Mt$-facts is in $\Sol(\Spec,\SD)$ iff $\I\cup\{\Mt([a],[b])\mid(a,b)\in\MM(\SD)\}$ is in $\Sol(\K_{\Spec,\SD})$, where $[a]$ is the class of $a$ in $\I$.
Hence, $\cert(q,\Spec,\SD)=\cert(q,\K_{\Spec,\SD})$ for every CQ $q$ over the signature of $\Spec$.
\end{restatable}

\begin{proof}[Proof sketch]
The $\Mt$-facts use the classes of the matched entities in $\I$, and $r_\Mt$ holds iff matched entities share their class.
As $\Mt$ occurs neither in $\T$ nor in $q$, rules and answers are unaffected.
\end{proof}

By Propositions~\ref{prop:chase} and~\ref{prop:reduction}, the chase of \citeauthor{FKLPS23}~\shortcite{FKLPS23}, run on $\K_{\Spec,\SD}$, computes, once its $\Mt$-facts are removed, a universal solution of $\Spec$ for $\SD$ whenever it terminates.
As usual, we study the data complexity of \emph{CQ answering}: for a fixed specification $\Spec$ and a fixed CQ $q$, the problem asks, given a source database $\SD$ and a null-free tuple of sets $\vec{T}$, is $\vec{T}\in\cert(q,\Spec,\SD)$?
Since $\MA(\SD)$ and $\MM(\SD)$ are computed by evaluating FO queries, $\K_{\Spec,\SD}$ is computed in polynomial time if the built-ins are, and its TBox $\T\cup\{r_\Mt\}$ only contains egds whenever $\T$ does.
Therefore, by Proposition~\ref{prop:reduction}, CQ answering for $\Spec$ reduces to CQ answering over $\K_{\Spec,\SD}$, which is in \PTIME by Lemma~\ref{lem:egd-ptime} and Proposition~\ref{prop:univ-answers}, as stated by the following corollary.

\begin{restatable}{corollary}{rsCorPtime}
\label{cor:ptime}
Let $\Spec=\tup{\T,\Map,\Sch}$ be an ER-aware OBDA specification such that $\T$ only contains egds and the built-ins of $\Spec$ are decidable in polynomial time.
Then CQ answering for $\Spec$ is in \PTIME with respect to data complexity.
\end{restatable}

%% file: sections/answering.tex
\section{Query Answering}
\label{sec:answering}

As recalled in the introduction, OBDA answers queries by rewriting them into queries over the sources~\cite{CDLLR07,PLCD08}.
We now study when this is possible for ER-aware OBDA specifications.
We first show that matching mappings alone rule out FO-rewritability.
We then identify a class of specifications, which we call well-behaved, for which symmetric transitive closure suffices, and show that cyclic propagation of merges can make the problem \PTIME-hard.
Finally, we relate our semantics to canonical IRIs and to the classical reading of matches.

\smallskip
\noindent\textbf{Rewritability.} Answers are tuples of sets, which a query over the sources cannot return directly.
We encode a set of answers as a flat relation of tuples $(\vec{g},\ell,c)$, meaning that $c$ belongs to the $\ell$-th component of the answer identified by $\vec{g}$.
Here, $\ell$ ranges over a fixed set of reserved constants, identifiers $\vec{g}$ are tuples of fixed arity, and an answer may have several identifiers, but each identifier determines a single answer.
A Boolean CQ has at most one certain answer, the empty tuple, which has no components: for a Boolean CQ, the encoding is a Boolean value, which is true iff the empty tuple is a certain answer.
Sets are rebuilt by a final grouping, e.g., \texttt{GROUP BY} with \texttt{ARRAY\_AGG} in SQL.

\begin{definition}
\label{def:rewritable}
Let $\Spec=\tup{\T,\Map,\Sch}$ be an ER-aware OBDA specification and let $\mathcal{L}$ be a query language.
CQ answering for $\Spec$ is \emph{rewritable} in $\mathcal{L}$ if, for every CQ $q$, there is a query $q'$ in $\mathcal{L}$ over $\Sch$ that computes, on every source database $\SD$, an encoding of $\cert(q,\Spec,\SD)$.
\end{definition}

\smallskip
\noindent\textbf{Two stages.} Since matches depend only on the sources, the merges they induce can be computed before any reasoning with the ontology.
Let $\approx$ be the least equivalence relation over the entities of $\Spec$ and $\SD$ that contains $\MM(\SD)$, and let $\I_\approx$ be the instance obtained from $\MA(\SD)$ by replacing each entity with its $\approx$-class and each value $v$ with $\{v\}$.
The chase of $\K_{\Spec,\SD}$ can first apply $r_\Mt$ as long as possible, which yields $\I_\approx$ together with the $\Mt$-facts.
Afterwards, $r_\Mt$ is never applicable again, since $\Mt$ does not occur in $\T$ and merges keep the two classes of each $\Mt$-fact equal. Hence the chase continues with the rules of $\T$ only, starting from $\I_\approx$.
The first stage computes the connected components of the undirected graph of matches.
This is in \Lclass~\cite{Rein08}, but, as the following theorem shows, CQ answering is not FO-rewritable, already without any ontology.

\begin{restatable}{theorem}{rsThmNotFO}
\label{thm:not-fo}
CQ answering for ER-aware OBDA specifications is \Lclass-hard with respect to data complexity, under FO reductions, even when the ontology is empty and the mapping assertions and matching mappings have CQ bodies without built-ins.
Therefore, it is not FO-rewritable.
\end{restatable}

\begin{proof}[Proof sketch]
Take the mapping assertion $\mathsf{st}(u,v)\leadsto\mathit{Src}(\mathtt{n}(u))\wedge\mathit{Tgt}(\mathtt{n}(v))$ and the matching mapping $\mathsf{edge}(u,v)\leadsto\mathtt{n}(u)\approx\mathtt{n}(v)$.
Then the Boolean CQ $\exists x\,\mathit{Src}(x)\wedge\mathit{Tgt}(x)$ has a certain answer iff the two nodes in $\mathsf{st}$ are connected in the undirected graph $\mathsf{edge}$.
Reachability in directed graphs of out-degree at most one is \Lclass-complete under FO reductions~\cite{Imme99}, and reduces to undirected connectivity by dropping the outgoing edge of the target: the remaining component of the target is the tree of the nodes that reach it.
\end{proof}

Theorem~\ref{thm:not-fo} implies that recursion is unavoidable as soon as matches are closed under transitivity.
Its proof also applies when the merges are specified in the ontology instead, by the mapping assertion $\mathsf{edge}(u,v)\leadsto\mathit{Edge}(\mathtt{n}(u),\mathtt{n}(v))$ and the entity-egd $\mathit{Edge}(x,y)\ra x=y$, so recursion is unavoidable wherever merges are specified.

\smallskip
\noindent\textbf{Rewriting with symmetric transitive closure.} We now show that, for a class of tgds and egds in which merges propagate acyclically, symmetric transitive closure is all that is needed beyond FO.
Let \FOSTC be FO extended with the symmetric transitive closure operator.
We first fix the egds that we allow.
Attribute functionalities state that each entity has at most one value at a position, as $e_1$ and $e_2$ in Example~\ref{ex:running} and functionality assertions on attributes in DL-Lite$_\mathcal{A}$~\cite{PLCD08}:

\begin{definition}
\label{def:attr-funct}
Let $P$ be a KB predicate, and let $\kappa$ be an entity position and $\pi$ a value position of $P$.
An \emph{attribute functionality} with \emph{key} $\kappa$ at $\pi$ is a value-egd of the form $P(\vec{u})\wedge P(\vec{u}')\ra y=z$, where $\vec{u}$ and $\vec{u}'$ are tuples of distinct variables that share exactly one variable, at $\kappa$, and $y$ and $z$ are at $\pi$ in $\vec{u}$ and in $\vec{u}'$, respectively.
\end{definition}

Entity merges are derived by entity-egds that compare two atoms and may require that some of their entities are already merged:

\begin{definition}
\label{def:join-rule}
Let $\alpha_x$ and $\alpha_y$ be KB atoms, and let $\beta$ be a conjunction of built-in atoms.
A \emph{two-atom entity-egd} is an entity-egd of the form $\alpha_x\wedge\alpha_y\wedge\beta\ra x=y$, where $x$ occurs in the body only once, in $\alpha_x$, $y$ occurs only once, in $\alpha_y$, and every other entity argument of $\alpha_x$ and $\alpha_y$ is a variable that occurs either once in the body, or once in $\alpha_x$ and once in $\alpha_y$.
The latter variables are the \emph{join variables} of the rule.
A value position of $\alpha_x$ or $\alpha_y$ is \emph{read} if it hosts a constant or a variable occurring elsewhere in the body.
\end{definition}

For instance, a \emph{role functionality} $P(u,x)\wedge P(u,y)\ra x=y$, for a predicate $P$ of type $\tup{\ent,\ent}$, is a two-atom entity-egd with join variable $u$.
So is $e_3$, with join variable $x$ and equated variables $z$ and $z'$.
Two-atom entity-egds also capture matching rules in the ontology, which we discuss in the next section.
A two-atom entity-egd propagates merges from the entities at its join variables to those at $x$ and $y$: by $e_3$, merging two persons merges their employers.

We bound this propagation by grouping templates into sorts.
For a position $\pi$, let $\mathit{tpl}(\pi)$ be the least set of templates such that $f\in\mathit{tpl}(\pi)$ if some assertion of $\MA$ has $f$ at $\pi$ in its head, and $\mathit{tpl}(\pi')\subseteq\mathit{tpl}(\pi)$ if some tgd has a frontier variable at $\pi'$ in its body and at $\pi$ in its head.
Since tgd heads have no constants, $\mathit{tpl}(\pi)$ contains the templates of all the entities at $\pi$, in the retrieved database and in the facts derived from it by the tgds.
Let $\equiv$ be the least equivalence relation on templates such that $f\equiv g$ for each matching mapping with templates $f$ and $g$ in its head, and such that, for each two-atom entity-egd, all the templates in $\mathit{tpl}(\pi_x)\cup\mathit{tpl}(\pi_y)$ are equivalent, where $\pi_x$ and $\pi_y$ are the positions of $x$ and $y$.
We call the $\equiv$-classes \emph{sorts}, and say that an entity $f(\vec{c})$ is \emph{of sort} $s$ if $f\in s$.
The \emph{sort graph} has the sorts as nodes, and an edge from the sort of $f$ to the sort of $g$ whenever, for some two-atom entity-egd, $f\in\mathit{tpl}(\pi)$ for the position $\pi$ of a join variable and $g\in\mathit{tpl}(\pi_x)$.
Intuitively, matches and two-atom entity-egds only merge entities of the same sort, and an edge from a sort $s$ to a sort $s'$ means that merging entities of sort $s$ may merge entities of sort $s'$.

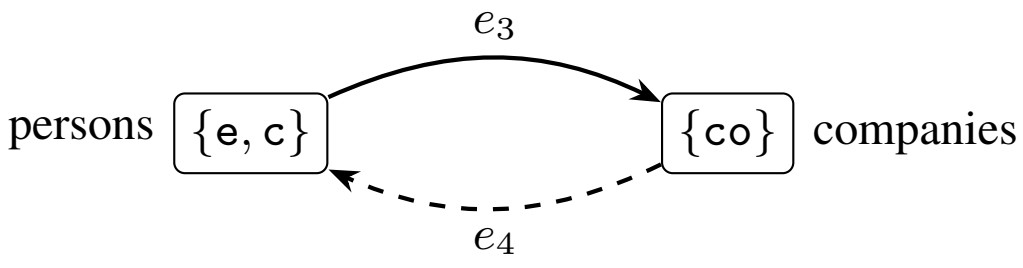
\begin{figure}[t]
\centering
\begin{tikzpicture}[
  sort/.style={draw,rounded corners=2pt,inner sep=3pt,minimum height=5mm,font=\small},
  E/.style={-{Stealth[length=2mm]},thick},
  lbl/.style={font=\footnotesize}]
  \node[sort,label={[lbl]left:persons}] (p) {$\{\tE,\tC\}$};
  \node[sort,label={[lbl]right:companies},right=22mm of p] (c) {$\{\tCo\}$};
  \draw[E] (p) to[bend left=25] node[lbl,above]{$e_3$} (c);
  \draw[E,dashed] (c) to[bend left=25] node[lbl,below]{$e_4$} (p);
\end{tikzpicture}
\caption{The sort graph of Example~\ref{ex:sort-graph}.
Nodes are sorts, i.e., sets of equivalent templates.
The solid edge is due to $e_3$, and the dashed edge, due to $e_4$, makes the graph cyclic.}
\label{fig:sort-graph}
\end{figure}

\begin{example}
\label{ex:sort-graph}
Consider the specification of Example~\ref{ex:running}.
By $m_1$ and $m_2$, $\mathit{tpl}(\CI[1])=\{\tE,\tC\}$, $\mathit{tpl}(\Emp[1])=\{\tE\}$, and $\mathit{tpl}(\Emp[2])=\{\tCo\}$, and, by $t_1$, $\mathit{tpl}(\mathit{Pers}[1])=\{\tE,\tC\}$.
The matching mapping $m_3$ makes $\tE\equiv\tC$, whereas $e_3$ adds no equivalence, since its equated variables $z$ and $z'$ are both at $\Emp[2]$.
Hence, there are two sorts: $\{\tE,\tC\}$, for persons, and $\{\tCo\}$, for companies.
Since the join variable $x$ of $e_3$ is at $\Emp[1]$, the sort graph has a single edge, from the sort of $\tE$ to that of $\tCo$, i.e., from $\{\tE,\tC\}$ to $\{\tCo\}$, drawn solid in Figure~\ref{fig:sort-graph}: merging two persons may merge their employers, but merging two companies never merges persons.
Assume now that the ontology also has a predicate $\mathit{CEO}$ of type $\tup{\ent,\ent}$, populated by a mapping assertion with head $\mathit{CEO}(\tCo(k),\tE(i))$, and the role functionality
\[
(e_4)\quad\mathit{CEO}(u,x)\wedge\mathit{CEO}(u,y)\ra x=y,
\]
stating that each company has at most one CEO.
Since $\mathit{tpl}(\mathit{CEO}[1])=\{\tCo\}$ and $\mathit{tpl}(\mathit{CEO}[2])=\{\tE\}$, the rule $e_4$ adds the dashed edge, from $\{\tCo\}$ to $\{\tE,\tC\}$, and the sort graph becomes cyclic: merging two persons may merge their employers, and hence their employers' CEOs, who are persons again.
\end{example}

We can now define the specifications we consider.

\begin{definition}
\label{def:wb}
Let $\Spec=\tup{\T,\Map,\Sch}$ be an ER-aware OBDA specification with $\T=\ST\cup\SE$, where $\ST$ is a set of tgds and $\SE$ a set of attribute functionalities and two-atom entity-egds.
Then $\Spec$ is \emph{well-behaved} if:
\begin{enumerate}[label=(\roman*),widest=iii]
\item all the attribute functionalities of $\SE$ at the same position $\pi$ have the same key, denoted $\kappa(\pi)$;
\item $\ST$ consists of constant-free linear tgds with no repeated variables in the body;
\item no variable at an active position of a tgd body occurs in the head;
\item in every entity-egd of $\SE$, an atom with an active read position $\pi$ has no other read position and no join variable, and $\kappa(\pi)$ is the position of $x$ or $y$ in that atom;
\item keys, the positions of $x$, $y$, and of join variables, and the read positions of the entity-egds of $\SE$ are not affected;
\item the sort graph is acyclic.
\end{enumerate}
\end{definition}

Intuitively, conditions (ii), (iii), and (v) ensure that tgds do not interact with merges, (i) and (iv) that merged values are determined by the class of their key, and (vi) that merges propagate acyclically.
In particular, tgds may write into active positions, but not read them.
Constant-free linear tgds with no repeated body variables include DL-Lite$_\mathcal{R}$ inclusions~\cite{CDLLR07}.
All the conditions are syntactic: they only involve the ontology and the templates in the heads of the mappings, and neither the source queries nor the data.
Hence, whether a specification is well-behaved can be checked once, in polynomial time in its size.

\begin{example}
\label{ex:wb}
The specification of Example~\ref{ex:running} is well-behaved: (i) its active positions are $\CI[2]$ and $\CI[3]$, both with key $\CI[1]$; (ii) $t_1$ is a constant-free linear tgd with no repeated variables; (iii) the variables $n$ and $p$ at the active positions of $t_1$ do not occur in its head; (iv) $e_3$ has no read positions; (v) no position is affected, since $t_1$ has no existential variables; and (vi) the sort graph, computed in Example~\ref{ex:sort-graph}, is acyclic.
Instead, a tgd $\CI(x,n,p)\ra\exists z\,\Emp(x,z)$ would violate (v), as it introduces nulls at the position of $z$ in $e_3$, and adding $e_4$ of Example~\ref{ex:sort-graph} would violate (vi).
\end{example}

In a well-behaved specification, tgds are not affected by merges: they are linear, so merges create no new assignments from their bodies, they do not read merged values, and they introduce no nulls at the positions involved in merges.
Hence a universal solution can be obtained by applying the tgds first, classically, even if they generate infinitely many facts, and the merges afterwards.
We are now able to present the main result of this section, which asserts that symmetric transitive closure suffices for well-behaved specifications.

\begin{restatable}{theorem}{rsThmSTC}
\label{thm:stc}
Let $\Spec$ be a well-behaved ER-aware OBDA specification.
Then CQ answering for $\Spec$ is rewritable in \FOSTC, with the built-ins occurring in $\Spec$.
Therefore, if these built-ins are decidable in logarithmic space, CQ answering for $\Spec$ is in \Lclass with respect to data complexity.
Moreover, the rewritings are expressible in SQL with recursion.
\end{restatable}

\begin{proof}[Proof sketch]
Let $\U$ be the classical chase of $\MA(\SD)$ \wrt $\ST$.
It may be infinite, but it is well defined, since it involves no egds.
We do not use the result of a non-terminating chase of \citeauthor{FKLPS23}~\shortcite{FKLPS23}, which is left open there: universality is shown directly.
Let ${\sim}$ be the least equivalence relation that contains $\MM(\SD)$ and is closed under the entity-egds of $\SE$, evaluated on $\U$ modulo ${\sim}$, over the entity terms of $\U$ (its entities and entity-nulls) and the entities of the matches.
A universal solution $\Wsol$ is obtained from $\U$ by replacing every entity term with its ${\sim}$-class, every value at an active position $\pi$ of a fact whose key is in a class $C$ with the set of all the values at $\pi$ in the facts of $\U$ whose key is in $C$, and every other value $v$ with $\{v\}$.
Thus value merges never cross classes, and a class collects the values of its members.
Next, ${\sim}$ is definable in \FOSTC.
Process the nodes of the sort graph in topological order, which exists by (vi).
On the entities of a node, ${\sim}$ is the STC of the matches between its templates and of the pairs related by an entity-egd of $\SE$ on atoms of $\U$, whose join variables are compared modulo ${\sim}$ on earlier nodes.
The atoms of $\U$ involved are retrieved by classical rewriting \wrt $\ST$~\cite{CaGL12} and unfolding \wrt $\MA$~\cite{PLCD08}.
Finally, the assignments from a CQ to $\Wsol$ correspond to the answers over $\U$ and ${\sim}$ of a union of CQs (UCQ), where joins on entities are taken modulo ${\sim}$, and the membership of a value in a merged cell is expressed through the key.
This UCQ is answered by classical rewriting and unfolding, after which ${\sim}$ is replaced by its \FOSTC definition, and the maximal answers are selected by an FO query over the flat encoding.
\end{proof}

Theorem~\ref{thm:stc} implies that, for well-behaved specifications, ER-aware OBDA can be implemented on top of any DBMS that supports recursive SQL, without materializing the merged data.

Since ${\sim}$ on a node of the sort graph only uses ${\sim}$ on its predecessors, the proof also bounds the recursion needed, as stated by the following corollary.

\begin{restatable}{corollary}{rsCorDepth}
\label{cor:depth}
Let $\Spec$ be a well-behaved ER-aware OBDA specification with ontology $\ST\cup\SE$, and let $d$ be the length of the longest path in its sort graph.
Then CQ answering for $\Spec$ is rewritable in \FOSTC, with the built-ins occurring in $\Spec$, by queries that nest STC at most $d+1$ times.
In particular, if no entity-egd of $\SE$ has join variables, a single level of STC suffices.
\end{restatable}

In SQL, the nesting depth is the number of strata of recursive common table expressions.
By Theorem~\ref{thm:not-fo}, one level cannot be avoided in general. We illustrate Theorem~\ref{thm:stc} and Corollary~\ref{cor:depth} on the running example.

\begin{example}
\label{ex:stc}
For the specification of Example~\ref{ex:running}, $\U$ extends $\MA(\SD)$ with the $\mathit{Pers}$-facts derived by $t_1$, ${\sim}$ only merges $\tE(\str{1})$ and $\tC(\str{7})$, and $\Wsol$ is the universal solution given in Example~\ref{ex:running}.
The sort graph of Example~\ref{ex:sort-graph} has a single edge, so $d=1$: the rewriting resolves persons first, and companies next.
\end{example}

\smallskip
\noindent\textbf{Cyclic propagation.} Acyclicity cannot be dropped, unless $\Lclass=\PTIME$.
If the sort graph has a cycle, as with the CEOs of Example~\ref{ex:sort-graph}, merges may propagate back to entities of the same sort, which in turn propagate further, and answering can become inherently sequential, as stated by the following theorem.

\begin{restatable}{theorem}{rsThmPtime}
\label{thm:ptime}
CQ answering for ER-aware OBDA specifications is \PTIME-hard with respect to data complexity, under logspace reductions, even when the ontology consists of two role functionalities and the mapping assertions and matching mappings have CQ bodies without built-ins; for such specifications, it is \PTIME-complete.
Therefore, it is not rewritable in \FOSTC, unless $\Lclass=\PTIME$.
\end{restatable}

\begin{proof}[Proof sketch]
Membership follows from Corollary~\ref{cor:ptime}.
Hardness is by reduction from path systems, a classical \PTIME-complete problem~\cite{Cook74}: given rules $(a,b,c)$, axioms, and a target $t$, decide whether $t$ is derivable.
Let the ontology consist of the functionalities of two roles $\mathit{Next}$ and $\mathit{Link}$, and let all entities be built by a single template, so that the sort graph has a loop.
Each element $x$, and a special entity $\top$, starts a $\mathit{Next}$-chain $x\ra(x,1)\ra\cdots\ra(x,2m)$, where $m$ is the number of rules.
Merging $x$ with $\top$ thus merges $(x,k)$ with $(\top,k)$, and hence their $\mathit{Link}$-successors, for every $k$.
For the $r$-th rule $(a,b,c)$:
\begin{itemize}
\item at index $2r-1$, the $\mathit{Link}$-successor of $(\top,2r-1)$ is $\top$ and that of $(a,2r-1)$ is a fresh entity $h_r$;
\item at index $2r$, the $\mathit{Link}$-successor of $(\top,2r)$ is $c$ and that of $(b,2r)$ is $h_r$;
\item all other $\mathit{Link}$-successors are fresh dummies.
\end{itemize}
A matching mapping merges each axiom with $\top$.
If $a$ and $b$ are merged with $\top$, then $h_r$ is merged with $\top$ and with $c$, hence $c$ with $\top$.
Conversely, the explicit equivalence that merges $\top$ with the derivable elements, and the corresponding chain nodes and successors, is closed under the functionalities: each $h_r$ is only linked to $\top$ and to $c$, and dummies to a single entity.
Unary predicates $\mathit{Top}$ and $\mathit{Tg}$ mark $\top$ and $t$, and the Boolean CQ $\exists x\,\mathit{Top}(x)\wedge\mathit{Tg}(x)$ has a certain answer iff $t$ is derivable.
\end{proof}

The following corollary shows that membership in \PTIME extends beyond egds.
Indeed, without (vi), the proof of Theorem~\ref{thm:stc} still yields a universal solution, and ${\sim}$ is a least fixpoint over polynomially many pairs of entities.

\begin{restatable}{corollary}{rsCorPtimeWb}
\label{cor:ptime-wb}
Let $\Spec=\tup{\ST\cup\SE,\Map,\Sch}$ be an ER-aware OBDA specification, where $\ST$ is a set of tgds and $\SE$ a set of attribute functionalities and two-atom entity-egds, such that $\Spec$ satisfies conditions (i)--(v) of Definition~\ref{def:wb} and its built-ins are decidable in polynomial time.
Then CQ answering for $\Spec$ is in \PTIME with respect to data complexity.
\end{restatable}

Within these specifications, Theorems~\ref{thm:stc} and~\ref{thm:ptime} and Corollary~\ref{cor:ptime-wb} thus draw the line between \Lclass and \PTIME at the acyclicity of the propagation of merges.

\smallskip
\noindent\textbf{Canonical identifiers.} The two stages also suggest a simple implementation on top of existing OBDA systems.
Let $\canon$ be a function that maps each entity of $\Spec$ and $\SD$ to a fixed representative of its $\approx$-class, e.g., the least one in lexicographic order, and every other entity to itself.
For a set of atoms or a CQ $X$, let $\canon(X)$ be obtained from $X$ by replacing each entity $e$ with $\canon(e)$.
The following proposition shows that, when the ontology has no egds, certain answers reduce to classical ones over the retrieved database in which every entity is replaced by its representative.

\begin{restatable}{proposition}{rsPropCanonical}
\label{prop:canonical}
Let $\Spec=\tup{\ST,\Map,\Sch}$ be an ER-aware OBDA specification where $\ST$ consists of constant-free tgds, let $\SD$ be a source database, and let $q$ be a CQ over the signature of $\Spec$.
Then $\cert(q,\Spec,\SD)$ is obtained from the classical certain answers of $\canon(q)$ over the KB $(\ST,\canon(\MA(\SD)))$, by replacing each representative with its $\approx$-class and each value $v$ with $\{v\}$.
\end{restatable}

\begin{proof}[Proof sketch]
A universal solution is obtained from the classical chase of $\canon(\MA(\SD))$ \wrt $\ST$, possibly infinite, by replacing each representative with its $\approx$-class and each value $v$ with $\{v\}$; its universality is shown directly, as for Theorem~\ref{thm:stc}.
Classes and singleton cells are pairwise equal or disjoint, so joins on them are equality joins, and the null-free answers are pairwise incomparable, hence all maximal.
\end{proof}

In practice, $\canon$ can be stored in a source table $\mathsf{canon}(a,\canon(a))$, computed by a recursive SQL query over the bodies of $\MM$, or materialized and maintained incrementally.
Joining each body of $\MA$ with $\mathsf{canon}$, and reading from it the representative of each entity, yields mapping assertions that retrieve $\canon(\MA(\SD))$ from $\SD$ extended with $\mathsf{canon}$.
Hence a classical OBDA engine that supports $\ST$ can be used unchanged, once $\mathsf{canon}$ is available.
This is the idea behind \emph{canonical IRIs}~\cite{XHBR18}, which Proposition~\ref{prop:canonical} provides with a formal justification.
Here, however, the classes are defined by the semantics of matching mappings, and not given as input.

\smallskip
\noindent\textbf{Conservativity.} The closed form of $\Wsol$ also clarifies the relationship with the classical semantics, in which matches are read as \texttt{owl:sameAs} links~\cite{CGHR15}.
The \emph{classical reading} of $\K_{\Spec,\SD}$ is its FO semantics, where egds are equalities, built-ins are interpreted by $\GB$, and the unique name assumption holds for values but not for entities.
Let $\cert_{\mathit{cl}}(q,\Spec,\SD)$ be the set of tuples of constants that are answers to $q$ in every model of the classical reading.
The following proposition shows that, for well-behaved specifications, the two semantics coincide whenever the classical reading is consistent.

\begin{restatable}{proposition}{rsPropConservative}
\label{prop:conservative}
Let $\Spec$ be a well-behaved ER-aware OBDA specification with no affected active position, and let $\SD$ be a source database such that the classical reading of $\K_{\Spec,\SD}$ is consistent.
Then, for every CQ $q$ over the signature of $\Spec$, $\cert(q,\Spec,\SD)=\{\tau(\vec{t})\mid\vec{t}\in\cert_{\mathit{cl}}(q,\Spec,\SD)\}$, where $\tau$ replaces each entity $e$ with the set of entities $e'$ such that $e=e'$ in every model of the classical reading, and each value $v$ with $\{v\}$.
\end{restatable}

\begin{proof}[Proof sketch]
The relation ${\sim}$ only uses the values of the atoms of $\U$, so it is also forced by the classical reading.
Hence, in a classical model, all the facts of $\U$ whose keys are in a class $C$ have equal values at each active position $\pi$, and, by the unique name assumption, the merged cells of $\Wsol$ are singletons.
Thus $\Wsol$ is, up to $\tau$, the quotient of $\U$ by ${\sim}$, which is a universal model of the classical reading.
The claim follows by Proposition~\ref{prop:univ-answers}, since answers with singleton cells are pairwise incomparable.
\end{proof}

Hence, for such specifications, our semantics coincides with the \texttt{owl:sameAs} reading whenever the latter is consistent, and, without matching mappings and entity-egds, with classical OBDA.
It departs from them only where they become inconsistent, as in Example~\ref{ex:running}, where it still returns meaningful answers.

%% file: sections/compilation.tex
\section{Matching Mappings and Matching Rules}
\label{sec:compilation}

In the framework of \citeauthor{FKLPS23}~\shortcite{FKLPS23}, ER is specified in the ontology, by entity-egds, typically with similarity built-ins, which we call \emph{matching rules}.
For instance, the rule
\[
\begin{array}{ll}
(r_1) & \CI(x,n,p)\wedge\CI(y,n',p')\\
      & \quad{}\wedge\Jacc(n,n',0.6)\ra x=y
\end{array}
\]
is the ontology-level counterpart of $m_3$ in Example~\ref{ex:running}.
Our framework allows both matching rules and matching mappings.
In this section, we compare them.
We first show that similarity tests can always be moved from the ontology to the mappings.
We then identify a class of matching rules that can be compiled into matching mappings, show that collective rules in general cannot, and conclude that the two formalisms are incomparable.

\smallskip
\noindent\textbf{Built-ins belong to the mappings.} For each built-in $B$ of arity $k$ occurring in $\T$, let $\hat{B}$ be a fresh KB predicate of type $\tup{\val,\ldots,\val}$, let $\hat\T$ be obtained from $\T$ by replacing $B$ with $\hat B$, and let $m_B$ be the mapping assertion
\[
\begin{array}{l}
\mathit{Vals}(x_1)\wedge\cdots\wedge\mathit{Vals}(x_k)\wedge B(x_1,\ldots,x_k)\\
\qquad\leadsto\hat B(x_1,\ldots,x_k),
\end{array}
\]
where $\mathit{Vals}$ is the source query returning the values at value arguments in $\MA(\SD)$, i.e., the union of the projections of the bodies of $\MA$ on the variables at value arguments of their heads, together with the value constants of $\T$.
The next result shows that this transformation preserves certain answers.

\begin{restatable}{proposition}{rsPropBuiltinElim}
\label{prop:builtin-elim}
Let $\Spec=\tup{\T,\Map,\Sch}$ be an ER-aware OBDA specification, and let $\hat\Spec=\tup{\hat\T,\Map\cup\{m_B\}_B,\Sch}$.
Then $\hat\T$ is built-in free and $\cert(q,\Spec,\SD)=\cert(q,\hat\Spec,\SD)$ for every source database $\SD$ and CQ $q$ over the signature of $\Spec$.
\end{restatable}

\begin{proof}[Proof sketch]
The built-in atoms of the ABox of $\K_{\Spec,\SD}$ are exactly the atoms of $\GB$ over the values of $\MA(\SD)$ and $\T$, which $m_B$ retrieves.
So $\K_{\hat\Spec,\SD}$ is obtained from $\K_{\Spec,\SD}$ by renaming $B$ into $\hat B$, which preserves solutions, up to the unused $B$-atoms, and the answers to $q$.
\end{proof}

Thus, as far as the semantics is concerned, the ontology can be assumed built-in free, whereas in the framework of \citeauthor{FKLPS23}~\shortcite{FKLPS23} similarity tests must occur in the rules, since there are no mappings.
Similarity is computed by the sources and exposed to the ontology as ordinary facts.
This is also convenient in practice, as $m_B$ can be evaluated with the indexes of the source DBMS and restricted by blocking conditions.
However, Proposition~\ref{prop:builtin-elim} only moves the \emph{tests}: the matching rules that use them remain in the ontology.
We now study when they can be moved to the mappings too.

\smallskip
\noindent\textbf{Pairwise rules.} Let the ontology have the form $\T=\ST\cup\SE\cup\R$, where $\ST$ and $\SE$ are built-in free sets of tgds and egds, and $\R$ is a set of matching rules.
We ask whether there is a set $\MM'$ of matching mappings such that $\tup{\ST\cup\SE\cup\R,\Map,\Sch}$ and $\tup{\ST\cup\SE,\Map\cup\MM',\Sch}$ have the same certain answers on every source database.
If so, we say that $\R$ is \emph{compiled} into $\MM'$.

A rule can be compiled if its decision depends on the source data only, and not on merges performed by other rules.
Under the semantics of \citeauthor{FKLPS23}~\shortcite{FKLPS23}, a merge may enable a rule in three ways. (a) Through \emph{entity joins}: if a variable occurs in two atoms, they may now be mapped to two facts whose entities were distinct but are now in the same class. (b) Through \emph{merged values}: a value-egd may add to a cell values coming from other facts. (c) Through \emph{tgds}: a tgd whose body joins two atoms may derive new facts after a merge.
The pairwise rules defined next exclude (a) and (c), and restrict (b).

\begin{definition}
\label{def:pairwise}
Let $\ST\cup\SE$ be a built-in free TBox, and let $r$ be a two-atom entity-egd of the form $\alpha_x\wedge\alpha_y\wedge\beta\ra x=y$ without join variables.
Then $r$ is \emph{pairwise} \wrt $\ST\cup\SE$ if:
\begin{enumerate}[label=(P\arabic*)]
\item the positions of $x$ and $y$ and the read positions are not affected, and each read position $\pi$ is either passive, or it is the only read position of its atom and each egd of $\SE$ with an equated variable at $\pi$ is an attribute functionality whose key is the position of $x$, or $y$, in that atom;
\item $\ST$ satisfies conditions (ii) and (iii) of Definition~\ref{def:wb}.
\end{enumerate}
A set $\R$ of matching rules is \emph{pairwise} \wrt $\ST\cup\SE$ if every rule in $\R$ is.
\end{definition}

Intuitively, a pairwise rule decides each merge from the source data only, whereas a \emph{collective} rule also depends on other merges.

\begin{example}
\label{ex:pairwise}
Rule $r_1$ is pairwise \wrt $\{t_1,e_1,e_2,e_3\}$: it has no join variables, its only read positions are the two occurrences of $\CI[2]$, which is active only because of the attribute functionality $e_1$, whose key $\CI[1]$ is the position of $x$ and $y$, and no position is affected.
In contrast, consider a predicate $\Wk$ of type $\tup{\ent,\ent,\val}$, stating that a person works for a company under a given name, and the rule
\[
\begin{array}{ll}
(r_2) & \Wk(x,z,n)\wedge\Wk(y,z,n')\\
      & \quad{}\wedge\Jacc(n,n',0.6)\ra x=y,
\end{array}
\]
stating that people with similar names working for the same company are the same.
It is a two-atom entity-egd with join variable $z$, hence not pairwise, and it is collective: whether two persons are merged depends on whether their companies are.
\end{example}

For an atom $\alpha$ with entity-variable $x$ and \emph{read variables} $\vec{u}$, i.e., the variables at its read positions, we write $\alpha[a,\vec{v}]$ for any instance of $\alpha$ with $a$ for $x$ and $\vec{v}$ for $\vec{u}$.
Let $q_\alpha(x,\vec{u})=\exists\vec{w}\,\alpha$ be the CQ with free variables $x$ and $\vec{u}$, let $\rew(q_\alpha)$ be its UCQ rewriting \wrt $\ST$ under the classical semantics~\cite{CDLLR07,CaGL12}, and let $\unf(\rew(q_\alpha))$ be its unfolding \wrt $\MA$~\cite{PLCD08}.
Since $x$ is an answer variable, each disjunct of $\unf(\rew(q_\alpha))$ is a source query $\chi(\vec{z})$ that binds $x$ to a template term $f(\vec{z}_x)$.
For a pairwise rule $r$, $\MM^r$ contains, for each pair of such disjuncts $\chi_x(\vec{z})$ for $\alpha_x$ and $\chi_y(\vec{z}')$ for $\alpha_y$, with templates $f$ and $g$, the matching mapping
\[
\chi_x(\vec{z})\wedge\chi_y(\vec{z}')\wedge\beta\leadsto f(\vec{z}_x)\approx g(\vec{z}'_y),
\]
where the read variables shared by $\alpha_x$ and $\alpha_y$ are identified. Let $\MM^\R=\bigcup_{r\in\R}\MM^r$.

\begin{example}
\label{ex:compilation}
For $r_1$, the query $q_{\alpha_x}(x,n)=\exists p\,\CI(x,n,p)$ has no rewriting \wrt $\{t_1\}$ other than itself, as $\CI$ occurs in no tgd head.
Its unfolding \wrt $\{m_1,m_2\}$ has two disjuncts, $\exists p,k\,\hr(i,n,p,k)$ with $x=\tE(i)$ and $\exists p\,\crm(j,n,p)$ with $x=\tC(j)$, and the same holds for $\alpha_y$.
Hence $\MM^{r_1}$ consists of four matching mappings, one per pair of disjuncts, e.g.,
\[
\begin{array}{l}
\hr(i,n,p,k)\wedge\hr(i',n',p',k')\wedge\Jacc(n,n',0.6)\\
\qquad\leadsto\tE(i)\approx\tE(i'),\\
\hr(i,n,p,k)\wedge\crm(j,n',p')\wedge\Jacc(n,n',0.6)\\
\qquad\leadsto\tE(i)\approx\tC(j).
\end{array}
\]
The second one is $m_3$, and the others compare $\crm$ with $\hr$ and each source with itself.
Thus $r_1$ also deduplicates within each source, which $m_3$ does not.
Conversely, the ontology cannot express $m_3$, since it does not see which source each fact comes from.

The same construction fails for $r_2$.
Suppose that \str{John Doe} and \str{J.\ Doe} work for $\tCo(\str{Yahoo!})$ and $\tCo(\str{Yahoo})$, two companies merged by another matching mapping.
A matching mapping for $r_2$ evaluated on the sources sees two persons with different employers, and misses the match.
Recovering it requires merging the employers first, i.e., evaluating the other matches inside the body.
\end{example}

For pairwise rules, instead, the construction is correct: it preserves the universal solutions computed by the chase, and certain answers whenever the chase terminates or the compiled specification is well-behaved.

\begin{restatable}{theorem}{rsThmCompilation}
\label{thm:compilation}
Let $\ST\cup\SE$ be a built-in free TBox, let $\R$ be a set of matching rules that is pairwise \wrt $\ST\cup\SE$, let $\Map$ be a set of mapping assertions and matching mappings over a source schema $\Sch$, let $\Spec=\tup{\ST\cup\SE\cup\R,\Map,\Sch}$, and let $\Spec'=\tup{\ST\cup\SE,\Map\cup\MM^\R,\Sch}$.
Then, for every source database $\SD$:
\begin{enumerate}[label=(\arabic*)]
\item every solution of $\Spec$ for $\SD$ satisfies the matches in $\MM^\R(\SD)$;
\item every universal solution of $\Spec'$ for $\SD$ produced by a terminating chase, extended with the built-in atoms of $\K_{\Spec,\SD}$, satisfies $\R$, hence it is a universal solution of $\Spec$;
\item if the chase of $\K_{\Spec',\SD}$ terminates, or if $\Spec'$ is well-behaved, then $\cert(q,\Spec,\SD)=\cert(q,\Spec',\SD)$ for every CQ $q$ over the signature of $\Spec'$.
\end{enumerate}
\end{restatable}

\begin{proof}[Proof sketch]
(1) If $(a,b)\in\MM^r(\SD)$, then by soundness of rewriting and unfolding $\ST$ classically entails from $\MA(\SD)$ two atoms $\alpha_x[a,\vec{v}]$ and $\alpha_y[b,\vec{w}]$ satisfying $\beta$.
Every solution of $\Spec$ has facts whose cells contain them, since read positions are not affected.
These facts give an assignment from the body of $r$, so $r$ forces $a$ and $b$ into the same class.
(2) The key property is that, under (P1) and (P2), every fact produced by the chase of $\K_{\Spec',\SD}$ has a \emph{classical provenance}.
If a fact has class $C$ at the position of $x$ and $v$ in a read cell, then $\ST$ classically entails from $\MA(\SD)$ an atom with some $a\in C$ at that position and $v$ at the read position.
This is shown by induction on the chase steps: entity merges only enlarge classes; by (P1), value merges at a read position only involve facts of the same class; and by (P2), tgds only copy passive cells, which are singletons.
Consider an assignment from the body of $r$ to the result of the chase, with $x,y$ mapped to $C_1,C_2$.
By provenance, it yields a match $(a,b)\in\MM^r(\SD)$ with $a\in C_1$ and $b\in C_2$.
Hence $C_1=C_2$, and the result satisfies $\R$.
By (1), every solution of $\Spec$, once its constants not occurring in $\K_{\Spec',\SD}$ are replaced by fresh nulls, is a solution of $\Spec'$, into which the result maps.
(3) follows from (2), and, for well-behaved specifications, from the argument of (2) applied to the universal solution $\Wsol$ built in the proof of Theorem~\ref{thm:stc}.
\end{proof}

\smallskip
\noindent\textbf{Collective rules.} The restriction to pairwise rules cannot be dropped: collective rules require a fixpoint that matching mappings with FO bodies cannot express.

\begin{restatable}{theorem}{rsThmCollective}
\label{thm:collective}
There is a specification $\Spec=\tup{\R,\Map,\Sch}$, with $\R$ a single two-atom entity-egd without built-ins and $\MM$ a single matching mapping with a CQ body, such that, for every finite set $\MM'$ of matching mappings whose bodies are FO queries with built-ins computable in \ACz, $\Spec$ and $\tup{\emptyset,\Map\cup\MM',\Sch}$ do not have the same certain answers.
\end{restatable}

\begin{proof}[Proof sketch]
Let $\R$ contain the variant $\Wk(x,z,n)\wedge\Wk(y,z,n)\ra x=y$ of $r_2$, which requires equal names, and let $\MM$ merge companies along the edges of a source table $\mathsf{link}$, encoding an undirected graph $G$.
Two persons with the same name, employed at companies $s$ and $t$, are merged iff $s$ and $t$ are connected in $G$, so the certain answers of $\exists z,n\,\Wk(x,z,n)$ are either their common class or two singletons.
Without $\R$, classes are the connected components of the matches.
Every entity on a chain of matches between the two persons ends up in their class, which only contains persons, even if it does not occur in $\MA(\SD)$.
So an equivalent $\MM'$ must match the two persons directly exactly when $s$ and $t$ are connected.
This would decide undirected $s$-$t$ connectivity, hence parity, in \ACz, which is impossible~\cite{FuSS84}.
\end{proof}

Theorems~\ref{thm:compilation} and~\ref{thm:collective} suggest a division of labor.
The similarity-based and pairwise part of ER can go to the mappings.
The collective part, i.e., the propagation of merges, belongs to the ontology.
Compilability and complexity are, however, independent.
Collective rules such as $r_2$ cannot always be moved into the mappings, but, by Theorem~\ref{thm:stc}, $r_2$ does not make answering harder than matching itself, as long as the sort graph is acyclic, e.g., without $e_3$, with which persons and companies form a cycle.
Pairwise rules can be handled either way: they can also be compiled into $\MM^\R$ first, and then answered as matching mappings.

\smallskip
\noindent\textbf{Matching mappings are source-aware.} Conversely, matching mappings can express ER policies that no ontology can.
We call a policy \emph{source-aware} if its decisions depend on the source of each record, as for $m_3$, which only compares records of different sources.
Example~\ref{ex:compilation} suggests that the ontology cannot express such policies, since it only sees the retrieved database, which does not record where facts come from.
The following proposition makes this precise.

\begin{restatable}{proposition}{rsPropSourceAware}
\label{prop:source-aware}
There are a source schema $\Sch$, a set $\MA$ of mapping assertions over $\Sch$, and a matching mapping $m$ over $\Sch$ with a CQ body without built-ins such that, for every TBox $\T$, the specifications $\tup{\T,\MA,\Sch}$ and $\tup{\emptyset,\MA\cup\{m\},\Sch}$ do not have the same certain answers on every source database.
\end{restatable}

\begin{proof}[Proof sketch]
Let $\MA$ map two tables $\mathsf{s}_1(i,n)$ and $\mathsf{s}_2(j,n)$ to $P(f(i),n)$ and $P(g(j),n)$, and let $m$ be $\mathsf{s}_1(i,n)\wedge\mathsf{s}_2(j,n)\leadsto f(i)\approx g(j)$.
Pick $c,d$ such that $f(c),f(d),g(d)$ do not occur in $\T$.
For $\SD_1=\{\mathsf{s}_1(c,a),\mathsf{s}_1(d,a)\}$ and $\SD_2=\{\mathsf{s}_1(c,a),\mathsf{s}_2(d,a)\}$, the retrieved databases are isomorphic via the renaming that swaps $f(d)$ and $g(d)$, which fixes the constants of $\T$.
Solutions of $\tup{\T,\MA,\Sch}$, and hence its certain answers, are invariant under such renamings.
With $m$, instead, the two entities of $\SD_2$ are merged, while those of $\SD_1$ are not, as witnessed by $q(x)=\exists n\,P(x,n)$.
\end{proof}

Provenance could be exposed in the ontology, e.g., with a predicate per source, but this is precisely the source-dependent vocabulary that a conceptual model should avoid.
Matching mappings can also use negation in their bodies, e.g., to match two records only if each is the \emph{unique} candidate of the other, or to keep the best-scoring candidate only.
We say that an ER-aware OBDA specification $\Spec$ is \emph{monotone} if, for all source databases $\SD\subseteq\SD'$ and every CQ $q$, every null-free tuple that is dominated by an answer to $q$ in every solution of $\Spec$ for $\SD$ is also dominated by an answer to $q$ in every solution of $\Spec$ for $\SD'$.
Such policies are not monotone, whereas specifications with UCQ mappings are, whatever their ontology, as shown by the following proposition.

\begin{restatable}{proposition}{rsPropNonmonotone}
\label{prop:nonmonotone}
Every ER-aware OBDA specification whose mapping assertions and matching mappings have UCQ bodies is monotone.
Therefore, there are a source schema $\Sch$, a set $\MA$ of mapping assertions over $\Sch$, and a matching mapping $m$ over $\Sch$ with an FO body such that, for every TBox $\T$ and every set $\MA'$ of mapping assertions over $\Sch$ with UCQ bodies, the specifications $\tup{\T,\MA',\Sch}$ and $\tup{\emptyset,\MA\cup\{m\},\Sch}$ do not have the same certain answers on every source database.
\end{restatable}

\begin{proof}[Proof sketch]
With UCQ bodies, $\SD\subseteq\SD'$ implies that the ABox of $\K_{\Spec,\SD}$ is contained in that of $\K_{\Spec,\SD'}$.
So every solution for $\SD'$, once its constants that do not occur in $\K_{\Spec,\SD}$ are replaced by fresh nulls, is a solution for $\SD$, and its answers yield answers of the original solution.
A matching mapping that matches the records of a table only when it has exactly two records is not monotone.
\end{proof}

\begin{table}[t]
\centering
\small
\setlength{\tabcolsep}{3pt}
\begin{tabular}{@{}lll@{}}
\toprule
Ontology & Data complexity & \\
\midrule
$\emptyset$ & \Lclass-complete & Th.~\ref{thm:not-fo},~\ref{thm:stc}\\
well-behaved (Def.~\ref{def:wb}) & \FOSTC; \Lclass-complete & Th.~\ref{thm:not-fo},~\ref{thm:stc}\\
(i)--(v), cyclic sort graph & \PTIME-complete & Th.~\ref{thm:ptime}, Cor.~\ref{cor:ptime-wb}\\
egds only & in \PTIME & Cor.~\ref{cor:ptime}\\
\midrule
Expressiveness & & \\
\midrule
pairwise rules & into mappings & Th.~\ref{thm:compilation}\\
collective rules & not always into mappings & Th.~\ref{thm:collective}\\
matching mappings & not into rules & Pr.~\ref{prop:source-aware},~\ref{prop:nonmonotone}\\
\bottomrule
\end{tabular}
\caption{Summary of the results; all specifications include matching mappings.}
\label{tab:summary}
\end{table}

Hence matching rules and matching mappings are incomparable: pairwise rules lie in their intersection, some collective rules are only expressible in the ontology, and source-aware or non-monotone policies only in the mappings.
Table~\ref{tab:summary} summarizes the results of Sections~\ref{sec:answering} and~\ref{sec:compilation}.

%% file: sections/related.tex
\section{Related Work}
\label{sec:related}

\noindent\textbf{Identity in OBDA.} In OBDA, the identity of entities is fixed by IRI templates, and most systems adopt the unique name assumption~\cite{PLCD08,XCKL18}.
\citeauthor{CGHR15}~\shortcite{CGHR15} studied OBDA over cross-linked datasets, where \texttt{owl:sameAs} links are stored in source tables, and showed how to restore rewritability, which \texttt{owl:sameAs} breaks; ER itself is assumed to be already performed.
\citeauthor{XHBR18}~\shortcite{XHBR18} proposed canonical IRIs, where mappings assign a representative to sets of equivalent IRIs, as a scalable alternative to \texttt{owl:sameAs}, and implemented them in Ontop~\cite{CCKK17}.
In materialization-based reasoners, \texttt{owl:sameAs} is handled by rewriting~\cite{MNPH15}.
In all these approaches, links are given as input, e.g., computed by link discovery tools such as Silk~\cite{VBGK09} and LIMES~\cite{NgAu11}, and must be consistent with the ontology.
Here, merges are specified declaratively by matching mappings and closed under transitivity and under the egds of the ontology, and conflicts are tolerated by merging values into sets.

Identification constraints in DL-Lite$_{\mathcal{A},id}$~\cite{CDLLR08b} and functionality assertions are entity-egds and value-egds that cause inconsistency under the classical semantics, and merges under ours.
Inconsistency-tolerant OBDA~\cite{LLRRS15} handles their violations by repairs, which choose among the conflicting values.
Sets of values keep all of them, as in early approaches to the integration of conflicting data~\cite{AKWS95,Dung96}.
Without the unique name assumption, functionality assertions identify entities also in DL-Lite, which raises data complexity~\cite{ACKZ09}.
Such identifications propagate as in congruence closure, which is \PTIME-complete~\cite{Koze77}; Theorem~\ref{thm:stc} shows that acyclic propagation keeps them in \Lclass.

\smallskip
\noindent\textbf{Logic-based ER.} Our framework builds on \citeauthor{FKLPS23}~\shortcite{FKLPS23,FKLPS24}, who combine ER and query answering in KBs with tgds and egds.
LACE~\cite{BiCG22} and its extensions~\cite{BCGI23,BCGI23replace} define collective ER over databases with hard and soft rules and denial constraints, under a semantics based on maximal solutions, implemented in ASP~\cite{XBCGI24}; see \citeauthor{BCGIX25}~\shortcite{BCGIX25} for an overview.
Matching dependencies~\cite{BeKL11}, Swoosh~\cite{BGMS09}, Dedupalog~\cite{ArRS09}, and the entity-linking framework of \citeauthor{BFKPT16}~\shortcite{BFKPT16} are further declarative approaches; see \citeauthor{PITP21}~\shortcite{PITP21} for a survey of ER.
Ontologies have also been used to guide data augmentation for ER~\cite{ScPL26}.
Query answering over resolved data has been studied by rewriting into Datalog for matching dependencies~\cite{GaBe12}.
None of these approaches considers ontologies accessed through mappings, nor the interplay between matching in the mappings and in the ontology.
Our distinction between pairwise and collective rules (Section~\ref{sec:compilation}) is the classical one of ER~\cite{BhGe07}, which we relate to compilability into the mappings.

\smallskip
\noindent\textbf{Query-driven ER.} Instead of resolving all the data in advance, query-driven approaches resolve only the entities relevant to a query~\cite{BhGe07,AlKM13}.
Closest to our work is BrewER~\cite{SZBN22}, which evaluates selection-projection SQL queries over a single dirty table as if the table had been cleaned by a black-box matching function and by aggregate functions that fuse the conflicting values of each entity into one value, and returns the answers progressively, in the order required by the query.
Our rewritings also resolve entities at query time, within the source query, so that similarity tests and blocking are evaluated by the source DBMS.
Our framework, however, goes beyond BrewER in several respects.
First, the data are spread over heterogeneous sources, and CQs join entities of different types, such as persons and their employers, whereas BrewER considers a single table with a single entity type and leaves joins to future work.
Second, the ontology reasons over the merged entities: tgds derive new facts, possibly with unknown values, and egds propagate merges across entity types, thus performing collective ER, which a matching function, comparing two records in isolation, cannot express.
Third, matching mappings are source queries, and can thus express policies that depend on other records, such as keeping only the best-scoring candidate.
Fourth, conflicting values are kept as sets rather than fused: no value is lost, functionalities and keys never cause inconsistency, and, under the conditions of Proposition~\ref{prop:conservative}, our semantics coincides with the classical one whenever the latter is consistent.
Finally, we give a logical semantics based on certain answers, and establish the complexity of query answering: recursion is unavoidable (Theorem~\ref{thm:not-fo}), recursive SQL suffices when merges propagate acyclically (Theorem~\ref{thm:stc}), and cyclic propagation can make answering \PTIME-complete (Theorem~\ref{thm:ptime}).
BrewER, in turn, minimizes the invocations of costly matchers, e.g., based on deep learning, and supports top-k queries and stop-and-resume execution, which is complementary to our work.

%% file: sections/conclusions.tex
\section{Conclusions}
\label{sec:conclusions}

Building on the set-based semantics of \citeauthor{FKLPS23}~\shortcite{FKLPS23}, we have brought logic-based ER into OBDA through matching mappings, which state that two entities built from the sources denote the same real-world individual. Query answering is not FO-rewritable as soon as matching mappings are present, but it is rewritable in FO with symmetric transitive closure, hence in SQL with recursion, for well-behaved specifications, while cyclic propagation of merges can make it \PTIME-complete.
For ontologies of constant-free tgds, certain answers reduce to classical certain answers with canonical IRIs.
Finally, pairwise matching rules can be compiled into matching mappings, collective ones in general cannot, and matching mappings can express source-aware policies that no ontology can.

Several directions remain open: a characterization of the compilable matching rules; conservativity beyond well-behaved specifications; more general egds, and tgds that read merged values or introduce nulls where merges happen; non-terminating chases with egds and tgds, open also for knowledge bases~\cite{FKLPS23}; GLAV mappings, and mappings over documents, as in ontology-based document spanning systems~\cite{LeSc20}; matches that are possible rather than certain, as in LACE~\cite{BiCG22}; and aggregate queries, as in Multi-OBDM~\cite{LLPS25}, where counting entities amounts to counting classes, while aggregating sets of conflicting values requires a dedicated semantics.
Finally, we plan an implementation on top of the OBDA systems Ontop~\cite{CCKK17} and Mastro~\cite{CDLL11}, and an evaluation on standard ER benchmarks, comparing virtual answering in recursive SQL against the materialization of $\mathsf{canon}$.

%% file: appendix.tex
\section{Proofs}
\label{app:proofs}

\subsection{Proofs for Section~\ref{sec:preliminaries}}
\label{app:support}

We first recall the relevant features of the chase of \citeauthor{FKLPS23}~\shortcite{FKLPS23}.
The initial instance $\I^\DB$ contains, for each atom $P(c_1,\ldots,c_n)$ of $\DB$, the fact $P(T_1,\ldots,T_n)$, where $T_i$ is the singleton class $[c_i]$ at entity arguments and $\{c_i\}$ at value arguments.
An entity-egd step on an assignment $\mu$ with $\mu(y)\neq\mu(z)$ replaces, everywhere, the classes $\mu(y)$ and $\mu(z)$ with their union.
A value-egd step on an assignment $\mu$ that maps the occurrences of $y$ and $z$ to sets that are not all equal replaces each of these cells with their union.
Facts that become equal are identified.
A tgd step takes an assignment from the body that cannot be extended as required by the satisfaction of the tgd, and adds the facts of the head, with fresh nulls for existential variables.
Egd steps never add facts and only make cells larger.

\rsLemEgdPtime*

\begin{proof}
With egds only, no tgd step occurs, so no null and no new constant is introduced: every class occurring in a fact is a set of entities of $\DB$, and every other cell is a set of values of $\DB$.
Let $n_E$ and $n_V$ be the number of entities and values of $\DB$, $m=|\DB|$, and $k$ the maximal arity.
For an instance $\I$ of the sequence, let $\AD_E(\I)$ be the set of classes occurring in its facts, and consider the triple formed by the number of classes in $\AD_E(\I)$, the number of facts, and the opposite of the sum of the cardinalities of the value cells of all facts.
An entity-egd step merges two classes of $\AD_E(\I)$, and so decreases their number.
A value-egd step does not change the classes and either identifies facts, decreasing the number of facts, or keeps the facts and strictly increases the sum of cardinalities, since some cell is strictly enlarged.
So every step decreases the triple lexicographically.
The three components range over at most $n_E+1$, $m+1$, and $m\cdot k\cdot n_V+1$ values, so every chase sequence has length at most $(n_E+1)(m+1)(m k n_V+1)$, which is polynomial in the size of $\DB$.
For a fixed $\T$, checking whether an egd is applicable amounts to enumerating the assignments from its body, which are polynomially many, and each step is computed in polynomial time.
The result is a universal solution by Proposition~\ref{prop:chase}.
\end{proof}

\subsection{Proofs for Section~\ref{sec:framework}}

\rsPropReduction*

\begin{proof}
Let $\K=\K_{\Spec,\SD}$, and for an instance $\I$ of $\Spec$ and $\SD$ without $\Mt$-facts, let $\I'=\I\cup\{\Mt([a],[b])\mid(a,b)\in\MM(\SD)\}$.
The entities and values of $\K$ are those of $\Spec$ and $\SD$, since the $\Mt$-facts contain exactly the entities of the matches.
Hence $\I'$ is an instance of $\K$ with the same equivalence relation as $\I$.
Since $\Mt$ does not occur in $\T$, every assignment from the body of a rule of $\T$ to $\I'$ is an assignment to $\I$, and vice versa.
Hence $\I'$ satisfies $\T$ iff $\I$ does, and $\I'$ satisfies $\MA(\SD)$ iff $\I$ does.
If $\I\in\Sol(\Spec,\SD)$, then $[a]=[b]$ for each match $(a,b)$, so $\I'$ satisfies the atom $\Mt(a,b)$ and the egd $r_\Mt$, whose assignments only map $x$ and $y$ to the classes of the $\Mt$-facts.
Hence $\I'\in\Sol(\K)$.
Conversely, let $\I''\in\Sol(\K)$ and let $\I$ be obtained from $\I''$ by removing its $\Mt$-facts.
For each match $(a,b)$, $\I''$ has a fact $\Mt(E_1,E_2)$ with $a\in E_1$ and $b\in E_2$, and $r_\Mt$ forces $E_1=E_2$, i.e., $a\sim b$.
Since $\I$ has the same equivalence relation as $\I''$, $\I\in\Sol(\Spec,\SD)$.
Thus the solutions of $\Spec$ are the solutions of $\K$ without their $\Mt$-facts, and every solution of $\Spec$ extends to one of $\K$ by adding $\Mt$-facts.
Since $q$ does not mention $\Mt$, $q^{\I}=q^{\I''}$ when $\I$ is obtained from $\I''$ in this way, and the certain answers coincide.
\end{proof}

\rsCorPtime*

\begin{proof}
By Proposition~\ref{prop:reduction}, $\cert(q,\Spec,\SD)=\cert(q,\K_{\Spec,\SD})$, and $\K_{\Spec,\SD}$ is computed in polynomial time, since $\MA$ and $\MM$ are fixed FO queries.
Its TBox contains egds only, so by Lemma~\ref{lem:egd-ptime} a universal solution $\U$ is computed in polynomial time.
For a fixed $q$, $q^\U$ is computed in polynomial time by enumerating assignments, and $A$ and its maximal tuples are obtained in polynomial time.
We conclude by Proposition~\ref{prop:univ-answers}.
\end{proof}

\subsection{Proofs for Section~\ref{sec:answering}}

\rsThmNotFO*

\begin{proof}
Let $\Spec$ be the specification with an empty ontology, the mapping assertion $\mathsf{st}(u,v)\leadsto\mathit{Src}(\mathtt{n}(u))\wedge\mathit{Tgt}(\mathtt{n}(v))$, and the matching mapping $\mathsf{edge}(u,v)\leadsto\mathtt{n}(u)\approx\mathtt{n}(v)$.
Let $q=\exists x\,\mathit{Src}(x)\wedge\mathit{Tgt}(x)$, and let $\SD$ be a source database where $\mathsf{st}$ contains a single pair $(s,t)$.
By Proposition~\ref{prop:reduction}, $\cert(q,\Spec,\SD)=\cert(q,\K_{\Spec,\SD})$, and the TBox of $\K_{\Spec,\SD}$ is $\{r_\Mt\}$.
By Lemma~\ref{lem:egd-ptime} and Proposition~\ref{prop:chase}, the chase of $\K_{\Spec,\SD}$ terminates with a universal solution $\U$.
The chase only merges the classes of $\mathtt{n}(a)$ and $\mathtt{n}(b)$ for each pair $(a,b)$ in $\mathsf{edge}$, so $\mathtt{n}(s)$ and $\mathtt{n}(t)$ are in the same class of $\U$ iff $s$ and $t$ are connected in the undirected graph $\mathsf{edge}$.
Hence $q$ has an assignment to $\U$ iff $s$ and $t$ are connected, and, by Proposition~\ref{prop:univ-answers}, this is the case iff the empty tuple is a certain answer.

Let $\mathrm{DGAP}_1$ be the problem of deciding, given a directed graph in which every node has at most one outgoing edge and two nodes $s,t$, whether $t$ is reachable from $s$.
It is \Lclass-complete under FO reductions~\cite{Imme99}.
Given such a graph, remove the outgoing edge of $t$, if any, and forget directions.
In the resulting graph, the component of $t$ consists exactly of the nodes from which $t$ is reachable in the original graph, since every node has a unique outgoing path.
This quantifier-free reduction, with $\mathsf{edge}$ the remaining edges and $\mathsf{st}=\{(s,t)\}$, shows \Lclass-hardness.
As \Lclass contains problems that are not in \ACz, e.g., parity~\cite{FuSS84}, the query is not FO-rewritable.
\end{proof}

\rsThmSTC*

\begin{proof}
Let $\SD_0$ be $\MA(\SD)$ together with the built-in atoms of $\K_{\Spec,\SD}$, and let $\U$ be the classical oblivious fair chase~\cite{CaGK13} of $\SD_0$ \wrt $\ST$, possibly infinite.
Let ${\sim}$ be the least equivalence relation on the entity terms of $\U$ and the entities of $\MM(\SD)$ that contains $\MM(\SD)$ and is closed under the entity-egds of $\SE$, defined as follows.
For an entity-egd $r:\alpha_x\wedge\alpha_y\wedge\beta\ra x=y$ of $\SE$, a pair of atoms $(f,f')$ of $\U$ is an \emph{$r$-witness} if there is a mapping $h$ of the variables of $r$ other than the join variables such that $h(\alpha_x)$ and $f$ agree on all positions except those of join variables, and likewise for $h(\alpha_y)$ and $f'$; $h(\beta)$ holds in $\GB$; and $f[\pi]\sim f'[\pi']$ for each join variable at position $\pi$ in $\alpha_x$ and $\pi'$ in $\alpha_y$.
Closure means that for every $r$-witness $(f,f')$ we have $f[\pi_x]\sim f'[\pi_y]$, where $\pi_x,\pi_y$ are the positions of $x,y$.
Let $[t]$ denote the class of $t$.
Positions that are not affected only host constants in $\U$; in particular, by (v), keys, the positions of $x$, $y$, and join variables, and read positions do.
Since matches only involve entities, and the positions of $x$ and $y$ host constants, nulls are only equivalent to themselves.
For an active position $\pi$ of $P$ with key $\kappa=\kappa(\pi)$ and a class $C$, let
\[
\mathit{Val}(\pi,C)=\{f[\pi]\mid f\text{ is a $P$-atom of }\U\text{ with }f[\kappa]\in C\}.
\]
For an atom $f$ of $\U$, let $\Wsol(f)$ be the fact obtained from $f$ by replacing each entity term $t$ with $[t]$, each term at an active position $\pi$ with $\mathit{Val}(\pi,[f[\kappa(\pi)]])$, and each other value term $t$ with $\{t\}$.
Let $\Wsol$ be the instance of $\Spec$ and $\SD$ with equivalence relation ${\sim}$ and set of facts $\{\Wsol(f)\mid f\in\U\}$.

\emph{$\Wsol$ is a solution.} It satisfies $\SD_0$, since $\SD_0\subseteq\U$ and every cell of $\Wsol(f)$ contains the corresponding term of $f$.
It satisfies the matches by definition of ${\sim}$.
Consider an attribute functionality with key $\kappa$ and $y,z$ at $\pi$, and an assignment that maps its two atoms to $\Wsol(f)$ and $\Wsol(f')$.
The shared variable forces $[f[\kappa]]=[f'[\kappa]]$, and by (i) the cells at $\pi$ are $\mathit{Val}(\pi,[f[\kappa]])=\mathit{Val}(\pi,[f'[\kappa]])$, so the egd is satisfied.
Consider an entity-egd $r$ of $\SE$ and an assignment $\mu$ that maps $\alpha_x$ to $\Wsol(f)$ and $\alpha_y$ to $\Wsol(f')$.
Join variables are mapped to classes, so $f[\pi]\sim f'[\pi']$ for each of them.
Passive read cells are singletons, so the values of $f$ and $f'$ at read positions, and the built-in facts that $\mu$ uses, agree with a mapping $h$ satisfying $\beta$.
If $\alpha_x$ has an active read position $\pi$, then by (iv) it has no other read position and no join variable, and $\kappa(\pi)=\pi_x$, so the value $v$ used at $\pi$ is in $\mathit{Val}(\pi,[f[\pi_x]])$.
So $v=f''[\pi]$ for an atom $f''$ with $f''[\pi_x]\sim f[\pi_x]$, and we replace $f$ by $f''$; likewise for $\alpha_y$.
The resulting pair is an $r$-witness, so by closure $\mu(x)=\mu(y)$.
Consider a tgd with body $P(\vec{t})$ and an assignment $\mu$ that maps its body to $\Wsol(f)$, for some $f\in\U$.
By (ii), the body is constant-free with no repeated variables, so mapping each body variable to the term of $f$ at its position is a homomorphism $h$ from the body to $f$.
Since $\U$ is closed under $\ST$, $h$ extends to $h'$ with $h'(\psi)\subseteq\U$, where $\psi$ is the head.
Let $\mu'$ map each head atom $\gamma$ to $\Wsol(h'(\gamma))$, and each variable accordingly.
This is an assignment, since all the occurrences of a head variable $z$ are mapped to classes or cells containing $h'(z)$.
It satisfies the conditions of tgd satisfaction: a frontier entity-variable $x$ is mapped to $[h(x)]=\mu(x)$; a frontier value-variable $x$ occurs once in the body, at a position that is passive by (iii), so $\mu^\cap(x)=\{h(x)\}$, and every head cell assigned to $x$ contains $h(x)$.

\emph{$\Wsol$ is universal.} Let $\I\in\Sol(\Spec,\SD)$.
We define $g$ on the terms of $\U$ along the chase, such that $g(c)=c$ for constants and every atom $f\in\U$ has a fact $F_f\in\I$ with $g(f[i])\in F_f[i]$ for all $i$.
For $f\in\SD_0$, $F_f$ exists since $\I$ satisfies $\SD_0$.
If a tgd fires on $f$ with homomorphism $h$, mapping its body atom to $F_f$ gives an assignment $\mu$, since the body has no repeated variables and no constants.
Let $\mu'$ be an extension of $\mu$ to the head as required by tgd satisfaction.
For each existential variable $z$, let $g(h'(z))$ be an element of $\mu'(z)$ if $z$ is an entity-variable, and of $\mu'^\cap(z)$ otherwise.
For a frontier variable $x$, $g(h(x))\in\mu(x)=\mu'(x)$, or $g(h(x))\in\mu^\cap(x)\subseteq\mu'^\cap(x)$.
Hence every head atom $\gamma$ has the fact $F=\mu'(\gamma)$ with $g(h'(\gamma)[j])\in F[j]$ for all $j$.
Let $\approx_\I$ be the relation on the entities of $\U$ and of $\MM(\SD)$ that holds when two entities are in the same class of $\I$.
It contains the matches, since $\I$ satisfies them.
It is closed under the entity-egds of $\SE$, when ${\sim}$ is replaced by $\approx_\I$ in the definition of witnesses: if $(f,f')$ is such a witness, then mapping $\alpha_x$ to $F_f$, $\alpha_y$ to $F_{f'}$, and the atoms of $\beta$ to the facts of $\I$ that dominate the corresponding built-in atoms is an assignment.
Indeed, join variables are mapped to classes of $\I$ that contain $\approx_\I$-related entities, hence coincide, and every read cell contains the corresponding value.
As $\I$ satisfies $r$, $F_f[\pi_x]=F_{f'}[\pi_y]$, which contains $f[\pi_x]$ and $f'[\pi_y]$.
Hence, by induction on the definition of ${\sim}$, ${\sim}\subseteq{\approx_\I}$ on entities.
We show that $g$ is a homomorphism from $\Wsol$ to $\I$, with $\Wsol(f)$ mapped into $F_f$.
At an entity position $i$, if $f[i]$ is a null its class is $\{f[i]\}$.
Otherwise, all members of $[f[i]]$ are entities, and they are in the class of $f[i]$ in $\I$, since ${\sim}\subseteq{\approx_\I}$.
This class is $F_f[i]$, since $f[i]=g(f[i])\in F_f[i]$.
Passive value positions are immediate.
At an active position $\pi$ with key $\kappa$, let $v\in\mathit{Val}(\pi,[f[\kappa]])$, i.e., $v=f'[\pi]$ for a $P$-atom $f'\in\U$ with $f'[\kappa]\sim f[\kappa]$.
These keys are constants, so $F_f[\kappa]$ and $F_{f'}[\kappa]$ are the same class of $\I$.
Since $\pi$ is active, by (i) there is an attribute functionality with key $\kappa$ and $y,z$ at $\pi$.
Mapping its two atoms to $F_f$ and $F_{f'}$ is an assignment, since its only shared variable is at $\kappa$.
As $\I$ satisfies it, $F_f[\pi]=F_{f'}[\pi]\ni g(v)$.

\emph{Certain answers.} Extending $\Wsol$ with the facts $\Mt([a],[b])$, for $(a,b)\in\MM(\SD)$, yields a universal solution of $\K_{\Spec,\SD}$: it is a solution by Proposition~\ref{prop:reduction}, and $g$ extends to the $\Mt$-facts of every solution of $\K_{\Spec,\SD}$, since these facts contain the classes of the matched entities.
As $q$ does not mention $\Mt$, by Propositions~\ref{prop:reduction} and~\ref{prop:univ-answers}, $\cert(q,\Spec,\SD)$ is the set of maximal tuples of the set $A$ obtained from $q^\Wsol$ as in Proposition~\ref{prop:univ-answers}.

\emph{Assignments.} Let $q(\vec{x})=\exists\vec{y}\,\alpha_1\wedge\cdots\wedge\alpha_m$.
Since $\Wsol(f)=\Wsol(f')$ may hold for $f\neq f'$, every assignment $\mu$ from $q$ to $\Wsol$ is determined by atoms $f_1,\ldots,f_m\in\U$ with $\mu(\alpha_i)=\Wsol(f_i)$, satisfying the following conditions.
For each occurrence $(i,j)$ of a value term at position $\pi$ of $\alpha_i$, let $\mathit{cell}(i,j)$ be $\{f_i[\pi]\}$ if $\pi$ is passive, and $\mathit{Val}(\pi,[f_i[\kappa(\pi)]])$ otherwise.
The conditions are:
(a) the terms of the $f_i$'s at the occurrences of each entity-variable are $\sim$-equivalent;
(b) the term at an occurrence of an entity $e$ is $\sim$-equivalent to $e$;
(c) for each value-variable, the cells of its occurrences have a common element;
(d) a value $c$ belongs to the cell of each of its occurrences.
The answer is formed by the classes of the free entity-variables and by the intersections of the cells of the free value-variables.

\emph{Rewriting.} As usual, an entity $f(\vec{c})$ is represented in source queries by a tuple of fixed arity, formed by a reserved constant for $f$ and by $\vec{c}$, padded with a reserved constant.
Let $E(s,t)$ stand for $s=t\vee{\sim}(s,t)$, and for an active position $\pi$ of $P$ with key $\kappa$, let
\[
\mathit{Mem}_\pi(e,v)=\exists e',\vec{w}\;\big(E(e,e')\wedge P(\vec{w})\big),
\]
where $P(\vec{w})$ has $e'$ at $\kappa$, $v$ at $\pi$, and fresh variables elsewhere.
Then $v\in\mathit{Val}(\pi,[e])$ iff $\U\cup{\sim}\models\mathit{Mem}_\pi(e,v)$.
Replace each $\alpha_i$ by $P_i(\vec{w}_i)$, with fresh variables $\vec{w}_i$, and let $w_{i,j}$ be the variable at occurrence $(i,j)$.
Conjoin:
\begin{itemize}
\item $E(w_{i,j},w_{i',j'})$ for consecutive occurrences of each entity-variable, and $E(w_{i,j},e)$ for each occurrence of an entity $e$;
\item for each value-variable $x$, a fresh witness $v_x$ and, for each occurrence $(i,j)$ at position $\pi$, the formula $\mathit{In}_{i,j}(v_x)$, which is $v_x=w_{i,j}$ if $\pi$ is passive and $\mathit{Mem}_\pi(w_{i,\kappa(\pi)},v_x)$ otherwise.
Likewise, $\mathit{In}_{i,j}(c)$ for each occurrence of a value $c$.
\end{itemize}
By the conditions above, the assignments correspond to the tuples of terms of $\U$ satisfying the resulting formula $\hat q$.
For a tuple of such terms, let $\vec{g}$ consist of: $w_{i,j}$ for the first occurrence $(i,j)$ of each free entity-variable; and, for each occurrence $(i,j)$ of each free value-variable, $w_{i,j}$ if it is passive and $w_{i,\kappa(\pi)}$ if it is active.
Then $\vec{g}$ determines the answer: the class of $w_{i,j}$, and the intersection of the sets $\{w_{i,j}\}$ and $\mathit{Val}(\pi,[w_{i,\kappa(\pi)}])$.
Let $\mathit{Comp}_x(\vec{g},c)$ be $E(g_x,c)$ for an entity-variable $x$, and, for a value-variable $x$, the conjunction of $c=w_{i,j}$ over its passive occurrences and of $\mathit{Mem}_\pi(w_{i,\kappa(\pi)},c)$ over its active ones.
Let
\[
Q(\vec{g},\ell,c,\vec{c})=\exists\cdots\;\hat q\wedge\textstyle\bigvee_{x}\big(\ell=\ell_x\wedge\mathit{Comp}_x(\vec{g},c)\big)\wedge\bigwedge_{x}\mathit{Comp}_x(\vec{g},c_x),
\]
where $x$ ranges over the free variables and $\vec{c}=(c_x)_x$.
If $q$ is Boolean, the disjunction is empty, and the rewriting is instead the Boolean query $\exists\cdots\,\hat q$, which is treated as $Q$ below.
The last conjunct requires every component to contain a constant, so that tuples with a component consisting of nulls only are discarded.
After distributing disjunctions, $Q$ is a UCQ over the predicates of $\U$ and ${\sim}$.
Since ${\sim}$ does not occur in $\ST$, $\U\cup{\sim}$ is the classical chase of $\SD_0\cup{\sim}$, so the tuples of constants satisfying $Q$ over $\U\cup{\sim}$ are the classical certain answers of $Q$.
By the remarks above, the projection of these certain answers on $(\vec{g},\ell,c)$ encodes the set $A$.
Tuples whose identifier contains a null are not certain answers of $Q$; they correspond to the answers with a component without constants, which Proposition~\ref{prop:univ-answers} discards.
Since $\ST$ consists of linear tgds, $Q$ has a UCQ rewriting \wrt $\ST$~\cite{CaGL12}, which we unfold \wrt $\MA$~\cite{PLCD08}.
Finally, ${\sim}$ is replaced by its \FOSTC definition, which we now give.
Templates are injective and have disjoint ranges.
Entities at non-affected positions of $\U$ are built by templates in $\mathit{tpl}$ of their position, since tgds are constant-free, and the entities of a match are built by the templates in the head of a matching mapping.
By induction on the definition of ${\sim}$, equivalent entities have $\equiv$-equivalent templates: matches relate templates in the same class by definition of $\equiv$, and an entity-egd of $\SE$ relates entities with templates in $\mathit{tpl}(\pi_x)\cup\mathit{tpl}(\pi_y)$, which are all equivalent.
For a node $s$ of the sort graph, let ${\sim_s}$ be the restriction of ${\sim}$ to entities with templates in $s$, and let
\[
E_s(a,b)=\mathit{Match}_s(a,b)\vee\textstyle\bigvee_{r}J_r(a,b),
\]
where $\mathit{Match}_s$ is the union of the bodies of the matching mappings with templates in $s$, with $a,b$ bound to their head terms, $r$ ranges over the entity-egds of $\SE$ with $\mathit{tpl}(\pi_x)\cup\mathit{tpl}(\pi_y)\subseteq s$, and $J_r(a,b)$ expresses that some $r$-witness has $a$ at $\pi_x$ and $b$ at $\pi_y$.
Namely, $J_r$ is obtained from the UCQ rewriting \wrt $\ST$ and the unfolding \wrt $\MA$ of the CQ $\alpha_x\wedge\alpha_y$, where each join variable is renamed apart into $z_1$ in $\alpha_x$ and $z_2$ in $\alpha_y$, and $x$, $y$, the variables $z_1,z_2$, and the read variables are answer variables, which is sound since their positions are not affected by (v), by conjoining $\beta$ and $z_1=z_2\vee z_1\sim z_2$ for each join variable.
Note that witnesses only use the values of the atoms themselves, also at active read positions, so no membership formula is needed here.
Since the entities at join variables have templates in a node with an edge to $s$, which is distinct from $s$ by (vi), $z_1\sim z_2$ refers to ${\sim_{s'}}$ for a node $s'$ preceding $s$ in a topological order.
Then ${\sim_s}$ is $\mathrm{STC}_{a,b}[E_s(a,b)]$, by induction on the topological order: one inclusion holds as ${\sim_s}$ contains $E_s$ and is an equivalence relation; the other holds as the STC of the $E_s$, for all nodes $s$, contains the matches, is closed under the entity-egds of $\SE$, and only relates entities of the same node.
Unfolding these definitions yields an \FOSTC formula whose nesting depth is bounded by the number of nodes.
Maximal tuples are selected by the FO formula
\[
\mathit{Enc}(\vec{g},\ell,c)\wedge\neg\exists\vec{g}'\,\big(\mathit{Dom}(\vec{g},\vec{g}')\wedge\neg\mathit{Dom}(\vec{g}',\vec{g})\big),
\]
where $\mathit{Enc}$ is the encoding of $A$ and $\mathit{Dom}(\vec{g},\vec{g}')=\forall\ell,c\,(\mathit{Enc}(\vec{g},\ell,c)\ra\mathit{Enc}(\vec{g}',\ell,c))$.
By the above, this encodes $\cert(q,\Spec,\SD)$.
\FOSTC queries are evaluated in logarithmic space~\cite{Rein08}, and STC is expressible with recursive common table expressions in SQL.
\end{proof}

\rsCorDepth*

\begin{proof}
In the proof of Theorem~\ref{thm:stc}, the definition of ${\sim_s}$ is an STC whose body $E_s$ only mentions ${\sim_{s'}}$ for the nodes $s'$ with an edge to $s$.
By induction on the length of the longest path ending in $s$, the definition of ${\sim_s}$ nests at most that length plus one STCs.
If no entity-egd of $\SE$ has join variables, the sort graph has no edges, and each $E_s$ is an FO formula.
\end{proof}

\rsThmPtime*

\begin{figure}[t]
\centering
\begin{tikzpicture}[
  node distance=6mm and 14mm,
  obj/.style={draw,rounded corners=2pt,inner sep=2pt,minimum height=5mm,font=\small},
  chain/.style={draw,circle,inner sep=1pt,minimum size=6mm,font=\scriptsize},
  L/.style={-{Stealth[length=2mm]},thick},
  R/.style={-{Stealth[length=2mm]},thick,dashed}]
  \node[obj] (top) {$\top$};
  \node[chain,right=of top] (t1) {$\top_{2r-1}$};
  \node[chain,right=of t1] (t2) {$\top_{2r}$};
  \node[obj,below=12mm of top] (a) {$a$};
  \node[chain,right=of a] (a1) {$a_{2r-1}$};
  \node[chain,right=of a1] (a2) {$a_{2r}$};
  \node[obj,below=12mm of a] (b) {$b$};
  \node[chain,right=of b] (b1) {$b_{2r-1}$};
  \node[chain,right=of b1] (b2) {$b_{2r}$};
  \draw[L] (top) -- node[above,font=\scriptsize]{$\mathit{Next}^{*}$} (t1);
  \draw[L] (t1) -- node[above,font=\scriptsize]{$\mathit{Next}$} (t2);
  \draw[L] (a) -- node[above,font=\scriptsize]{$\mathit{Next}^{*}$} (a1);
  \draw[L] (a1) -- node[above,font=\scriptsize]{$\mathit{Next}$} (a2);
  \draw[L] (b) -- node[above,font=\scriptsize]{$\mathit{Next}^{*}$} (b1);
  \draw[L] (b1) -- node[above,font=\scriptsize]{$\mathit{Next}$} (b2);
  \node[obj,right=22mm of a2] (m) {$h_r$};
  \node[obj,above=of m] (c) {$c$};
  \node[obj,above=of c] (topr) {$\top$};
  \node[obj,below=of m] (d1) {$d_{a,2r}$};
  \node[obj,below=of d1] (d2) {$d_{b,2r-1}$};
  \draw[R] (t1) to[bend left=18] (topr);
  \draw[R] (t2) -- (c);
  \draw[R] (a1) to[bend left=32] (m);
  \draw[R] (a2) -- (d1);
  \draw[R] (b1) to[bend right=12] (d2);
  \draw[R] (b2) to[bend right=8] (m);
\end{tikzpicture}
\caption{Gadget of Theorem~\ref{thm:ptime} for the $r$-th rule $(a,b,c)$.
Solid edges are $\mathit{Next}$ ($\mathit{Next}^{*}$ abbreviates the chain up to index $2r-1$), dashed edges are $\mathit{Link}$, and the two occurrences of $\top$ denote the same entity.
If $a\sim\top$, the chains of $a$ and $\top$ are merged and $h_r\sim\top$; if $b\sim\top$, then $h_r\sim c$.
Both together yield $c\sim\top$.}
\label{fig:gadget}
\end{figure}
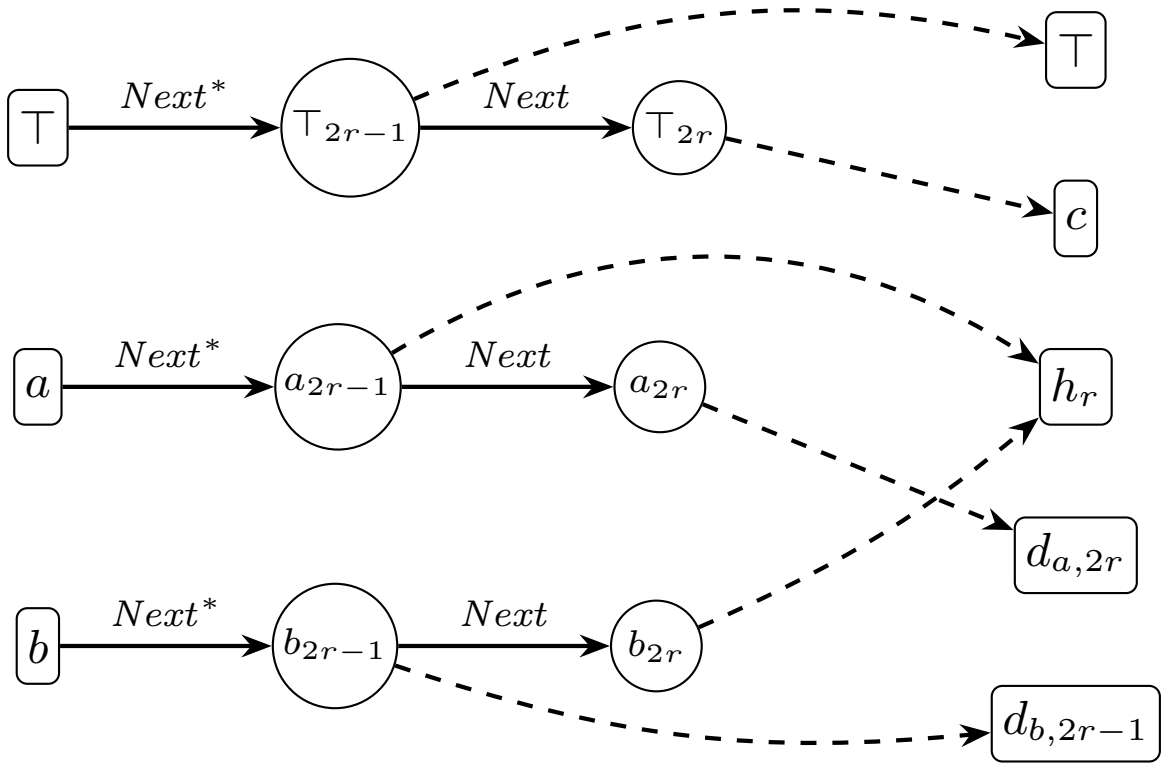

\begin{proof}
Membership in \PTIME follows from Corollary~\ref{cor:ptime}.
For hardness, recall that a path system consists of a finite set $X$, a set $\Gamma\subseteq X^3$ of rules $(a,b,c)$, a set $A\subseteq X$ of axioms, and a target $t\in X$.
The derivable elements form the least set containing $A$ and containing $c$ whenever it contains $a$ and $b$, for some rule $(a,b,c)$.
Deciding whether $t$ is derivable is \PTIME-complete under logspace reductions~\cite{Cook74}.

Let the ontology consist of the role functionalities $\mathit{Next}(x,y)\wedge\mathit{Next}(x,z)\ra y=z$ and $\mathit{Link}(x,y)\wedge\mathit{Link}(x,z)\ra y=z$, with $\mathit{Next}$ and $\mathit{Link}$ of type $\tup{\ent,\ent}$.
Let $\Sch$ have tables $\mathsf{next}(u,v)$, $\mathsf{link}(u,v)$, $\mathsf{top}(u)$, $\mathsf{ax}(u)$, and $\mathsf{tg}(u)$.
Let $\MA$ map $\mathsf{next}$ and $\mathsf{link}$ to $\mathit{Next}$ and $\mathit{Link}$, and $\mathsf{top},\mathsf{ax},\mathsf{tg}$ to unary predicates $\mathit{Top},\mathit{Ax},\mathit{Tg}$, using a single template $\mathtt{o}$.
Let $\MM=\{\mathsf{ax}(u)\wedge\mathsf{top}(w)\leadsto\mathtt{o}(u)\approx\mathtt{o}(w)\}$, and let the query be $\exists x\,\mathit{Top}(x)\wedge\mathit{Tg}(x)$.
Since all entities are built by $\mathtt{o}$, the sort graph consists of a single node with a loop, so the specification violates only condition (vi) of Definition~\ref{def:wb}.

Given a path system with rules $\gamma_1,\ldots,\gamma_m$, $\gamma_r=(a_r,b_r,c_r)$, the source database has nodes $\top$, every $x\in X$, chain nodes $(x,k)$ for $x\in X\cup\{\top\}$ and $1\leq k\leq 2m$, nodes $h_r$ for each rule, and dummy nodes $d_{x,k}$.
Its $\mathsf{next}$-edges form, for each $x\in X\cup\{\top\}$, the chain $x\ra(x,1)\ra\cdots\ra(x,2m)$.
Its $\mathsf{link}$-edges are as follows, for each rule $r$ (see Figure~\ref{fig:gadget}):
\begin{itemize}
\item index $2r-1$: $(\top,2r-1)\ra\top$, $(a_r,2r-1)\ra h_r$, and $(x,2r-1)\ra d_{x,2r-1}$ for $x\neq a_r$;
\item index $2r$: $(\top,2r)\ra c_r$, $(b_r,2r)\ra h_r$, and $(x,2r)\ra d_{x,2r}$ for $x\neq b_r$.
\end{itemize}
Finally, $\mathsf{top}=\{\top\}$, $\mathsf{ax}=A$, and $\mathsf{tg}=\{t\}$.
This database is computable in logarithmic space.
Every node has at most one $\mathit{Next}$-successor and one $\mathit{Link}$-successor; let $\mathit{lk}(u)$ denote the $\mathit{Link}$-successor of $u$.
We identify each node $u$ with the entity $\mathtt{o}(u)$.
By Proposition~\ref{prop:reduction}, Lemma~\ref{lem:egd-ptime}, and Proposition~\ref{prop:chase}, the chase of $\K_{\Spec,\SD}$ terminates with a universal solution, whose classes are those of the least equivalence ${\sim}$ that contains $A\times\{\top\}$ and such that, whenever $u\sim u'$, their $\mathit{Next}$-successors, if both exist, are equivalent, and likewise for $\mathit{Link}$.
By Proposition~\ref{prop:univ-answers}, the query has a certain answer iff $t\sim\top$.
Let $\mathit{Der}$ be the set of derivable elements.

\emph{If $t\in\mathit{Der}$ then $t\sim\top$.} By induction on derivations.
Axioms are equivalent to $\top$ by the matches.
Let $(a_r,b_r,c_r)$ be a rule with $a_r\sim\top$ and $b_r\sim\top$.
Along the $\mathit{Next}$-chains, $(a_r,k)\sim(\top,k)$ and $(b_r,k)\sim(\top,k)$ for all $k$.
Then $h_r=\mathit{lk}((a_r,2r-1))\sim\mathit{lk}((\top,2r-1))=\top$ and $h_r=\mathit{lk}((b_r,2r))\sim\mathit{lk}((\top,2r))=c_r$, so $c_r\sim\top$.

\emph{If $t\sim\top$ then $t\in\mathit{Der}$.} Let ${\simeq}$ be the equivalence generated by: $x\simeq\top$ and $(x,k)\simeq(\top,k)$ for $x\in\mathit{Der}$ and all $k$; and $\mathit{lk}((x,k))\simeq\mathit{lk}((\top,k))$ for $x\in\mathit{Der}$ and all $k$.
We show that ${\simeq}$ satisfies the closure conditions, so that ${\sim}\subseteq{\simeq}$.
The classes of chain nodes are $\{(\top,k)\}\cup\{(x,k)\mid x\in\mathit{Der}\}$ and singletons.
Their members have $\mathit{Next}$-successors in the same class, and $\mathit{Link}$-successors that are equivalent by definition.
The other nodes have no successors, except elements and $\top$, which only have $\mathit{Next}$-successors.
So it suffices to show that the class of $\top$ contains no element outside $\mathit{Der}$, and that no other class contains two elements.
The generating pairs among non-chain nodes are: $\top$ with each $x\in\mathit{Der}$; $\top$ with $h_r$ if $a_r\in\mathit{Der}$, and with the dummies of index $2r-1$ of derivable elements; and $c_r$ with $h_r$ if $b_r\in\mathit{Der}$, and with the dummies of index $2r$ of derivable elements.
Each dummy occurs in a single pair, and each $h_r$ is only paired with $\top$ and with $c_r$.
Suppose an element $y\notin\mathit{Der}$ is equivalent to $\top$, and consider a simple path from $\top$ to $y$ in the graph of generating pairs.
Its last edge is not $\top$--$y$, and not through a dummy, which has degree one.
So it is $h_r$--$c_r$ with $c_r=y$ and $b_r\in\mathit{Der}$, and the path reaches $h_r$ from $\top$, so $a_r\in\mathit{Der}$.
Hence $y=c_r\in\mathit{Der}$, a contradiction.
Similarly, a class not containing $\top$ contains at most one element $c_r$, together with nodes $h_r$ and dummies.
Hence $t\sim\top$ implies $t\simeq\top$, i.e., $t\in\mathit{Der}$.

Since \FOSTC queries are evaluated in logarithmic space, a rewriting in \FOSTC would imply $\Lclass=\PTIME$.
\end{proof}

\smallskip
\rsCorPtimeWb*

\begin{proof}
The parts of the proof of Theorem~\ref{thm:stc} showing that $\Wsol$ is a universal solution do not use (vi).
Without (vi), ${\sim}$ is still the least fixpoint of the operator that adds the matches and the pairs at $\pi_x,\pi_y$ of the $r$-witnesses modulo the current relation.
Witnesses only involve constants at non-affected positions, i.e., entities of $\MA(\SD)$ and of the matches, which are polynomially many.
Whether a pair has a witness is decided by evaluating the unfolded rewriting of $J_r$, with the current relation in place of ${\sim}$, which takes polynomial time if built-ins are decidable in polynomial time.
Hence ${\sim}$, the answers of $Q$, and their maximal tuples are computed in polynomial time.
\end{proof}

\rsPropCanonical*

\begin{proof}
Write $\rho$ for $\canon$, extended to atoms and sets of atoms, and $[a]$ for the $\approx$-class of an entity $a$.
Let $\U_\rho$ be the classical oblivious fair chase of $\rho(\MA(\SD))=\canon(\MA(\SD))$, together with the built-in atoms of $\K_{\Spec,\SD}$, \wrt $\ST$, possibly infinite.
Since tgds are constant-free, the entities of $\U_\rho$ are representatives.
Let $\tau$ replace each entity $c$ with $[c]$, each entity-null $n$ with $\{n\}$, and each value term $t$ with $\{t\}$, and let $\Wsol$ be the instance of $\Spec$ and $\SD$ with equivalence relation $\approx$ whose facts are the images under $\tau$ of the atoms of $\U_\rho$.

\emph{$\Wsol$ is a solution.} For each atom $\alpha$ of $\MA(\SD)$, the fact $\tau(\rho(\alpha))$ has, at each position, a cell containing the term of $\alpha$, since $a\in[\rho(a)]$.
The matches are satisfied, since $\approx$ contains them.
Let $\mu$ be an assignment from the body of a tgd to $\Wsol$.
Classes and singleton cells are pairwise equal or disjoint, so all the occurrences of a value-variable are mapped to the same singleton, and $\mu$ corresponds to a homomorphism $h$ from the body to $\U_\rho$ with $\mu(x)=\tau(h(x))$ for every variable $x$.
Since $\U_\rho$ is closed under $\ST$, $h$ extends to $h'$ with $h'(\psi)\subseteq\U_\rho$, where $\psi$ is the head.
Mapping each head atom $\gamma$ to $\tau(h'(\gamma))$ satisfies the conditions of tgd satisfaction, since every frontier variable $x$ is mapped to $\tau(h(x))=\mu(x)$.

\emph{$\Wsol$ is universal.} Let $\I\in\Sol(\Spec,\SD)$.
Since $\I$ satisfies the matches, $a\approx b$ implies that $a$ and $b$ are in the same class of $\I$.
We define $g$ on the terms of $\U_\rho$ along the chase, with $g(c)=c$ for constants, such that every atom $f\in\U_\rho$ has a fact $F_f\in\I$ with $g(f[i])\in F_f[i]$ for all $i$.
For $f=\rho(\alpha)$ with $\alpha\in\MA(\SD)$, let $F_f$ be a fact of $\I$ that dominates $\alpha$: at an entity position, $F_f[i]$ is the class of the entity $a$ of $\alpha$ in $\I$, which contains $\rho(a)$, since $\rho(a)\approx a$.
Built-in atoms are handled by the built-in facts of $\I$.
If a tgd fires on $f_1,\ldots,f_k$ with homomorphism $h$, mapping its body atoms to $F_{f_1},\ldots,F_{f_k}$ is an assignment, since the cells assigned to the occurrences of a variable $x$ all contain $g(h(x))$, so that entity-variables are mapped to a single class and value-variables to cells with a common element.
Let $\mu'$ be an extension as required by tgd satisfaction, and define $g$ on the new nulls as in the proof of Theorem~\ref{thm:stc}.
Then $g$ is a homomorphism from $\Wsol$ to $\I$: a class $[c]$ is contained in the class of $c$ in $\I$, which is $F_f[i]$ since $c=g(c)\in F_f[i]$, and every singleton $\{t\}$ is mapped to $\{g(t)\}\subseteq F_f[i]$.

\emph{Answers.} As in the proof of Theorem~\ref{thm:stc}, $\Wsol$ extended with the $\Mt$-facts is a universal solution of $\K_{\Spec,\SD}$, so $\cert(q,\Spec,\SD)$ is the set of maximal tuples of the set $A$ obtained from $q^{\Wsol}$ as in Proposition~\ref{prop:univ-answers}.
The assignments from $q$ to $\Wsol$ correspond to the homomorphisms from $\canon(q)$ to $\U_\rho$, with answers related by $\tau$, since an entity $e$ belongs to the class $[c]$ iff $\rho(e)=c$.
An answer over $\Wsol$ is null-free iff the corresponding classical answer is a tuple of constants.
If one of two tuples of classes and singletons dominates the other, they are equal, so every tuple of $A$ is maximal. Since $\U_\rho$ is a universal model of the KB $(\ST,\canon(\MA(\SD)))$, the classical certain answers of $\canon(q)$ over this KB are the tuples of constants among its answers over $\U_\rho$.
Hence $\cert(q,\Spec,\SD)$ consists of the tuples $\tau(\vec{t})$, for the classical certain answers $\vec{t}$ of $\canon(q)$ over $(\ST,\canon(\MA(\SD)))$.
\end{proof}

\rsPropConservative*

\begin{proof}
We use the notation of the proof of Theorem~\ref{thm:stc}.
Since no active position is affected, every value at an active position of $\U$ is a constant.
Let $\mathcal{M}$ be a model of the classical reading.
By the universality of the classical chase, there is a homomorphism $g$ from $\U$ to $\mathcal{M}$ that is the identity on constants, up to the interpretation of constants in $\mathcal{M}$.
Let $a\approx_{\mathcal{M}}b$ hold for entities of $\U$ and of $\MM(\SD)$ when $\mathcal{M}$ interprets them as the same element.
It contains the matches, since $\mathcal{M}$ satisfies $r_\Mt$, and it is closed under the entity-egds of $\SE$: an $r$-witness $(f,f')$, with ${\sim}$ replaced by $\approx_{\mathcal{M}}$, yields, through $g$, a homomorphism from the body of $r$ to $\mathcal{M}$, since $r$-witnesses only use the values of $f$ and $f'$.
By induction, ${\sim}\subseteq{\approx_{\mathcal{M}}}$.

Let $\pi$ be an active position with key $\kappa$, and let $v,v'\in\mathit{Val}(\pi,C)$, with $v=f[\pi]$, $v'=f'[\pi]$ and $f[\kappa]\sim f'[\kappa]$.
Then $g(f)$ and $g(f')$ are facts of $\mathcal{M}$ with the same element at $\kappa$, and, by (i), an attribute functionality with key $\kappa$ and $y,z$ at $\pi$ forces $v$ and $v'$ to be interpreted as the same element.
By the unique name assumption on values, $v=v'$.
Hence every cell of $\Wsol$ is a singleton or a class.

Let $\U/{\sim}$ be the structure obtained from $\U$, together with the atoms $\Mt(a,b)$ for $(a,b)\in\MM(\SD)$, by identifying ${\sim}$-equivalent entities, where the entities of $\MM(\SD)$ that do not occur in $\U$ denote the element of their class.
It satisfies $\ST$, since tgd bodies are linear and have no repeated variables or constants, so every match into $\U/{\sim}$ lifts to a match into an atom of $\U$; it satisfies the matches and the entity-egds of $\SE$ by closure of ${\sim}$, using that read cells at active positions are singletons; and it satisfies the attribute functionalities by the previous paragraph.
It is universal among classical models, as every $g$ as above factors through $\U/{\sim}$, since ${\sim}\subseteq{\approx_{\mathcal{M}}}$.
Hence $\cert_{\mathit{cl}}(q,\Spec,\SD)$ is the set of null-free answers to $q$ over $\U/{\sim}$, with entities taken up to ${\sim}$.
In particular, two entities are equal in every model of the classical reading iff they are ${\sim}$-equivalent, since ${\sim}\subseteq{\approx_{\mathcal{M}}}$ for every model $\mathcal{M}$ and $\U/{\sim}$ is a model; so $\tau$ replaces each entity with its class in $\Wsol$.

Finally, $\tau$, extended to nulls by $n\mapsto\{n\}$, is a bijection between the facts of $\U/{\sim}$ other than the $\Mt$-facts and those of $\Wsol$: entities are replaced by their classes, and values $v$ by $\{v\}$, which is the cell of $\Wsol$ also at active positions.
For singleton cells, intersection-based joins coincide with equality joins, so the assignments from $q$ to $\Wsol$ are the images under $\tau$ of the homomorphisms from $q$ to $\U/{\sim}$.
If one of two tuples of classes and singletons dominates the other, they are equal, so all the null-free answers are maximal, and by the step \emph{Certain answers} in the proof of Theorem~\ref{thm:stc}, $\cert(q,\Spec,\SD)=\tau(\cert_{\mathit{cl}}(q,\Spec,\SD))$.
\end{proof}

\subsection{Proofs for Section~\ref{sec:compilation}}

We use the following observation.
Let $\K$ and $\K'$ be KBs, and let $\I$ be a solution of $\K'$ that satisfies the rules and the ABox of $\K$.
Replacing each constant of $\K'$ that does not occur in $\K$ with a fresh null of the same type yields a solution of $\K$, in which the classes of the constants of $\K$ are unchanged.
Indeed, the rules and the ABox of $\K$ do not mention the replaced constants, and assignments are preserved by injective renamings that fix the constants of $\K$.
We say that this solution is obtained by \emph{nulling} the constants that do not occur in $\K$.

\rsPropBuiltinElim*

\begin{proof}
Let $\K=\K_{\Spec,\SD}$ and $\hat\K=\K_{\hat\Spec,\SD}$.
By definition, the ABox of $\K$ contains the atoms of $\GB$ whose values occur in $\K$, i.e., in $\MA(\SD)$ or in $\T$.
The source query $\mathit{Vals}$ returns exactly these values, so $m_B(\SD)$ consists of the atoms $\hat B(\vec{v})$ such that $B(\vec{v})$ is in the ABox of $\K$.
Hence $\hat\K$ is obtained from $\K$ by renaming $B$ into $\hat B$ in the TBox and in the ABox, up to the implicit $B$-atoms, which neither $\hat\T$ nor $q$ mention and which we keep in both directions; the two KBs have the same constants.
Let $\rho$ be the renaming of $B$-facts into $\hat B$-facts on instances.
Rule satisfaction only depends on the facts of the instance and on the shape of the rules, and the syntactic restrictions on built-ins are preserved: tgd heads do not contain $\hat B$, and value-egds do not have $y$ or $z$ in $\hat B$-atoms.
So $\I\in\Sol(\K)$ iff $\rho(\I)\in\Sol(\hat\K)$.
Since $q$ mentions neither $B$ nor $\hat B$, $q^{\I}=q^{\rho(\I)}$, and the certain answers coincide by Proposition~\ref{prop:reduction}.
\end{proof}

\rsThmCompilation*

In the proofs of (1)--(3), $\U_{\mathrm{cl}}$ denotes the classical oblivious fair chase of $\MA(\SD)$, together with the built-in atoms of $\K_{\Spec,\SD}$, \wrt $\ST$, and \emph{classical atom} means an atom of $\U_{\mathrm{cl}}$.
Since non-affected positions of $\U_{\mathrm{cl}}$ only host constants, and since for constant-free linear tgds rewriting is sound and complete~\cite{CaGL12}, a tuple of constants $(a,\vec{v})$ is in $\unf(\rew(q_\alpha))(\SD)$ iff $\U_{\mathrm{cl}}$ contains an atom $\alpha[a,\vec{v}]$, i.e., an instance of $\alpha$ with $a$ at the position of $x$ and $\vec{v}$ at the read positions.
In particular, the entities of $\MM^\R(\SD)$ occur in $\MA(\SD)$, so the constants of $\K_{\Spec',\SD}$ are among those of $\K_{\Spec,\SD}$, and every instance of $\Spec'$ and $\SD$ is an instance of $\Spec$ and $\SD$.

\begin{proof}[Proof of (1)]
Let $\I\in\Sol(\Spec,\SD)$ and $(a,b)\in\MM^r(\SD)$.
Then there are classical atoms $\alpha_x[a,\vec{v}]$ and $\alpha_y[b,\vec{w}]$ such that $\beta(\vec{v},\vec{w})$ holds in $\GB$ and the values of the shared read variables coincide.
Since $\I$ satisfies $\MA(\SD)$ and $\ST$, an induction on the classical chase shows that $\I$ has, for every classical atom $f$, a fact $F$ with $f[i]\in F[i]$ at every non-affected position $i$.
Indeed, a linear tgd fired on $f$ yields an assignment from its body to $F$, whose extension, as required by tgd satisfaction, provides the facts for the head atoms, and frontier variables at non-affected head positions occur in the body at non-affected positions.
Map $\alpha_x$, $\alpha_y$ and the atoms of $\beta$ to the facts of $\I$ given for these classical atoms.
This yields an assignment from the body of $r$ to $\I$: the read positions and the positions of $x,y$ are not affected, so the cells assigned to each read variable contain the corresponding value, and $x,y$ are mapped to the classes of $a,b$.
Since $\I$ satisfies $r$, $a$ and $b$ are in the same class.
\end{proof}

\begin{proof}[Proof of (2)]
Let $\U'$ be produced by a terminating chase of $\K_{\Spec',\SD}$.
We show by induction on the chase steps that every instance $\I_k$ of the chase sequence satisfies two invariants.
\begin{enumerate}[label=(I\arabic*)]
\item For every fact $F$ of a predicate $P\neq\Mt$ there is a classical $P$-atom $f$ such that $f[i]\in F[i]$ at every non-affected entity position $i$, and $F[i]=\{f[i]\}$ at every non-affected passive value position $i$.
\item For every fact $F$ of a predicate $P\neq\Mt$, every active read position $\pi$ of an atom $\alpha_x$ or $\alpha_y$ of a rule of $\R$, with key $\kappa$ (the position of $x$ or $y$), and every $v\in F[\pi]$, there is a classical $P$-atom $f'$ with $f'[\kappa]\in F[\kappa]$ and $f'[\pi]=v$.
\end{enumerate}
Both hold for the initial instance.
Entity-egd steps, including those of $r_\Mt$, only enlarge classes.
Value-egd steps do not touch passive positions, and, by (P1), at an active read position $\pi$ they only merge the cells of two $P$-facts with the same class at $\kappa$, which preserves (I2).
Identifying equal facts preserves both invariants.
Consider a tgd step on an assignment that maps its body atom to a fact $F$, with witness $f$ by (I1).
Since the body is constant-free and has no repeated variables, the tgd classically applies to $f$, yielding classical head atoms.
A non-affected head position hosts a frontier variable that occurs in the body at a non-affected position.
By (P2), this body position is not active, hence it is passive and its cell is $\{f[i]\}$ by (I1).
Hence the new facts satisfy (I1), with the classical head atoms as witnesses.
They satisfy (I2) as well: an active read position $\pi$ is not affected by (P1), so it hosts a frontier variable copied from a passive singleton cell, and $\kappa$ is not affected.

Let $\U''$ extend $\U'$ with the built-in atoms of $\K_{\Spec,\SD}$, as facts with singleton cells.
Since $\ST\cup\SE$ is built-in free, the added facts create no new assignments for its rules, so $\U''$ still satisfies them.
Now let $\mu$ be an assignment from the body of $r\in\R$ to $\U''$, with $\mu(x)=C_1$ and $\mu(y)=C_2$, mapping $\alpha_x$ to $F_x$ and $\alpha_y$ to $F_y$.
For each read variable, pick a value in the intersection of its cells, and for the built-in atoms use the corresponding built-in facts, which hold in $\GB$.
If all read positions of $\alpha_x$ are passive, by (I1) there is a classical atom $\alpha_x[a,\vec{v}]$ with $a\in C_1$ carrying the chosen values.
Otherwise, by (P1), $\alpha_x$ has a single read position $\pi$, which is active, and by (I2) there is a classical atom $\alpha_x[a,v]$ with $a\in C_1$ carrying the chosen value.
The same holds for $\alpha_y$ with some $b\in C_2$.
The chosen values satisfy $\beta$ and agree on shared read variables, so $(a,b)\in\MM^r(\SD)$.
Since $\U''$ satisfies $r_\Mt$, $C_1=C_2$.
Hence $\U''$ satisfies $\R$.
Without its $\Mt$-facts, it is an instance of $\Spec$ and $\SD$ that satisfies $\T$, $\MA(\SD)$ with its built-in atoms, and the matches, i.e., a solution of $\Spec$.
For universality, let $\I\in\Sol(\Spec,\SD)$.
By (1), $\I$ satisfies $\MM^\R(\SD)$.
Extended with the facts $\Mt([a],[b])$ for the matches $(a,b)$ of $\Spec'$, it satisfies the rules and the ABox of $\K_{\Spec',\SD}$, so nulling the constants that do not occur in $\K_{\Spec',\SD}$ yields a solution $\I'$ of $\K_{\Spec',\SD}$.
By Proposition~\ref{prop:chase}, there is a homomorphism from $\U'$ to $\I'$.
Composing it with the inverse renaming of the nulled constants, and mapping the added built-in facts to themselves, which $\I$ contains, yields a homomorphism from $\U''$ to $\I$.
Hence $\U''$, without its $\Mt$-facts, is a universal solution of $\Spec$.
\end{proof}

\begin{proof}[Proof of (3)]
If the chase terminates, by (2) $\U''$ is a universal solution of $\Spec$, and $\U'$ one of $\Spec'$.
Since CQs only use KB atoms, $q^{\U''}=q^{\U'}$, so the certain answers coincide by Propositions~\ref{prop:reduction} and~\ref{prop:univ-answers}.
If $\Spec'$ is well-behaved, let $\Wsol'$ be the universal solution of $\Spec'$ defined in the proof of Theorem~\ref{thm:stc}.
The argument of (2) applies to $\Wsol'$, extended with the built-in atoms of $\K_{\Spec,\SD}$.
A fact $\Wsol'(f)$ has witness $f$ for (I1).
For (I2), every value in an active cell of $\Wsol'(f)$ at $\pi$ occurs at $\pi$ in a classical atom whose key is ${\sim}$-equivalent to $f[\kappa]$; entity merges, including those due to role functionalities, only enlarge classes, so the argument for (I1) and (I2) is unaffected.
Hence this extension satisfies $\R$, and we conclude as in the first case.
\end{proof}

\rsThmCollective*

\begin{proof}
Let $\Sch$ have tables $\mathsf{emp}(u,c,n)$ and $\mathsf{link}(c,c')$, let $\MA=\{\mathsf{emp}(u,c,n)\leadsto\Wk(\mathtt{p}(u),\mathtt{co}(c),n)\}$, let $\MM=\{\mathsf{link}(c,c')\leadsto\mathtt{co}(c)\approx\mathtt{co}(c')\}$, and let $\R=\{r_2'\}$, with $r_2'=\Wk(x,z,n)\wedge\Wk(y,z,n)\ra x=y$.
For an undirected graph $G$ with nodes $s\neq t$, let $\SD_G$ contain $\mathsf{link}(u,v)$ for each edge $\{u,v\}$, and $\mathsf{emp}(\str{1},s,\str{n})$ and $\mathsf{emp}(\str{2},t,\str{n})$.

In every solution of $\Spec$ for $\SD_G$, the companies of each connected component of $G$ are in the same class.
If $s$ and $t$ are connected, $r_2'$ applies, since the two names coincide, so $\mathtt{p}(\str{1})$ and $\mathtt{p}(\str{2})$ are in the same class in every solution.
If they are not connected, the chase, which terminates by Lemma~\ref{lem:egd-ptime}, merges exactly the companies of each component and nothing else.
Let $q(x)=\exists z,n\,\Wk(x,z,n)$.
By Propositions~\ref{prop:reduction} and~\ref{prop:univ-answers}, $\cert(q,\Spec,\SD_G)$ is $\{\tup{\{\mathtt{p}(\str{1}),\mathtt{p}(\str{2})\}}\}$ if $s,t$ are connected, and $\{\tup{\{\mathtt{p}(\str{1})\}},\tup{\{\mathtt{p}(\str{2})\}}\}$ otherwise.

Let $\MM'$ be a finite set of matching mappings, and suppose that $\Spec'=\tup{\emptyset,\Map\cup\MM',\Sch}$ has the same certain answers.
Since the ontology of $\Spec'$ is empty, by the two-stage property of Section~\ref{sec:answering} the chase of $\K_{\Spec',\SD_G}$ terminates after applying $r_\Mt$, and its result is obtained from $\MA(\SD_G)$ by replacing each entity with its class \wrt the equivalence generated by $\MM(\SD_G)\cup\MM'(\SD_G)$.
So the certain answers of $q$ are the classes of the persons.
If $s,t$ are connected, the class of $\mathtt{p}(\str{1})$ is $\{\mathtt{p}(\str{1}),\mathtt{p}(\str{2})\}$, so $\mathtt{p}(\str{1})$ and $\mathtt{p}(\str{2})$ are connected by a chain of matches whose entities all belong to this class.
Hence $(\mathtt{p}(\str{1}),\mathtt{p}(\str{2}))$ or its inverse is in $\MM'(\SD_G)$, since $\MM$ only matches companies.
If $s,t$ are not connected, neither pair is in $\MM'(\SD_G)$.
Thus, a fixed finite set of FO queries with \ACz built-ins decides $s$-$t$ connectivity in undirected graphs, via an FO reduction from $(G,s,t)$ to $\SD_G$.
This is impossible, since parity is not in \ACz~\cite{FuSS84} and reduces to undirected $s$-$t$ connectivity by an \ACz reduction.
\end{proof}

\rsPropSourceAware*

\begin{proof}
Let $\Sch$ have two binary tables $\mathsf{s}_1,\mathsf{s}_2$, let $P$ have type $\tup{\ent,\val}$, and let
\[
\MA=\{\mathsf{s}_1(i,n)\leadsto P(f(i),n),\ \mathsf{s}_2(j,n)\leadsto P(g(j),n)\},\qquad m=\mathsf{s}_1(i,n)\wedge\mathsf{s}_2(j,n)\leadsto f(i)\approx g(j).
\]
Let $\T$ be a TBox.
Since $\T$ has finitely many constants, there are distinct source values $c,d$ such that $f(c)$, $f(d)$, and $g(d)$ do not occur in $\T$.
Let $a$ be a value, $\SD_1=\{\mathsf{s}_1(c,a),\mathsf{s}_1(d,a)\}$, and $\SD_2=\{\mathsf{s}_1(c,a),\mathsf{s}_2(d,a)\}$.
Then $\MA(\SD_1)=\{P(f(c),a),P(f(d),a)\}$ and $\MA(\SD_2)=\{P(f(c),a),P(g(d),a)\}$.

Let $h$ be the permutation of $\SigE$ that swaps $f(d)$ and $g(d)$, and extend it to instances by applying it to the members of classes.
Then $h$ maps $\MA(\SD_1)$ onto $\MA(\SD_2)$ and fixes the constants of $\T$ and all values.
If $\mu$ is an assignment from a conjunction $\phi$ to $\I$, then $h\circ\mu$ is an assignment from $\phi$ to $h(\I)$: entity constants of $\phi$ occur in $\T$ or in the query, so they are fixed; value cells and built-in facts are unchanged.
Hence $h$ is a bijection from $\Sol(\T,\MA(\SD_1))$ to $\Sol(\T,\MA(\SD_2))$, which preserves the answers of every CQ $q$ whose constants are fixed by $h$, up to $h$.
So $\cert(q,\tup{\T,\MA,\Sch},\SD_2)=h(\cert(q,\tup{\T,\MA,\Sch},\SD_1))$.

Let $q(x)=\exists n\,P(x,n)$ and $\Spec'=\tup{\emptyset,\MA\cup\{m\},\Sch}$.
Since $\MM(\SD_1)=\emptyset$ and $\MM(\SD_2)=\{(f(c),g(d))\}$, by Propositions~\ref{prop:reduction} and~\ref{prop:univ-answers} and Lemma~\ref{lem:egd-ptime}, $\cert(q,\Spec',\SD_1)=\{\tup{\{f(c)\}},\tup{\{f(d)\}}\}$ and $\cert(q,\Spec',\SD_2)=\{\tup{\{f(c),g(d)\}}\}$.
If $\tup{\T,\MA,\Sch}$ had the same certain answers as $\Spec'$ on $\SD_1$, then on $\SD_2$ it would have $\{\tup{\{f(c)\}},\tup{\{g(d)\}}\}$, which differs from $\cert(q,\Spec',\SD_2)$.
\end{proof}

\rsPropNonmonotone*

\begin{proof}
Let $\SD\subseteq\SD'$, let $q$ be a CQ, let $\vec{T}$ be a null-free tuple dominated by an answer to $q$ in every solution for $\SD$, and let $\I'\in\Sol(\Spec,\SD')$.
By monotonicity of UCQs, $\MA(\SD)\subseteq\MA(\SD')$ and $\MM(\SD)\subseteq\MM(\SD')$, so $\I'$, extended with the $\Mt$-facts of its matches, satisfies the rules and the ABox of $\K_{\Spec,\SD}$.
Nulling the constants that do not occur in $\K_{\Spec,\SD}$ yields, by Proposition~\ref{prop:reduction}, a solution $\I$ of $\Spec$ for $\SD$, which has an answer to $q$ that dominates $\vec{T}$.
The inverse renaming maps the corresponding assignment to an assignment to $\I'$, whose answer contains the same constants, hence dominates $\vec{T}$, which is null-free and only contains constants of $\K_{\Spec,\SD}$.
For the second claim, let $\MA=\{\mathsf{r}(u,n)\leadsto N(\mathtt{n}(u),n)\}$ and let $m$ be the matching mapping
\[
\mathsf{r}(u,n)\wedge\mathsf{r}(v,n')\wedge u\neq v\wedge\neg\exists w,n''\,(\mathsf{r}(w,n'')\wedge w\neq u\wedge w\neq v)\leadsto\mathtt{n}(u)\approx\mathtt{n}(v),
\]
which matches the two records of $\mathsf{r}$ only if there are exactly two.
Let $q(z)=\exists w\,N(z,w)$, $\SD=\{\mathsf{r}(\str{1},\str{a}),\mathsf{r}(\str{2},\str{b})\}$ and $\SD'=\SD\cup\{\mathsf{r}(\str{3},\str{c})\}$.
Over $\tup{\emptyset,\MA\cup\{m\},\Sch}$, the certain answers of $q$ are $\{\tup{\{\mathtt{n}(\str{1}),\mathtt{n}(\str{2})\}}\}$ for $\SD$ and the three singletons for $\SD'$.
Suppose a specification with UCQ mapping assertions has the same certain answers.
Then $\tup{\{\mathtt{n}(\str{1}),\mathtt{n}(\str{2})\}}$ is dominated by an answer to $q$ in every solution for $\SD$, hence, by monotonicity, in every solution for $\SD'$, i.e., it satisfies the domination condition of certain answers for $\SD'$.
Since instances only use the finitely many constants of the KB, the null-free tuples satisfying this condition are finitely many, so this tuple is dominated by a maximal one, i.e., by a certain answer for $\SD'$, a contradiction.
\end{proof}